\pdfoutput=1
\documentclass[11pt,a4paper]{article}

\usepackage[margin=2.5cm]{geometry}
\usepackage{amsmath,amssymb}
\usepackage{graphicx}
\usepackage{booktabs}
\usepackage{multirow}
\usepackage[numbers,sort&compress]{natbib}
\usepackage{hyperref}
\hypersetup{hidelinks}

\title{PathRefiner: One-Step Reaction Path Refinement Driven by Physical Drift Fields}
\author{%
Shunbo Hu$^{1,\ast}$, Zhuo Chen$^{2}$, and Tianhao Su$^{3,\ast}$\\[6pt]
\footnotesize $^{1}$Institute for the Conservation of Cultural Heritage,\\[-1pt]
\footnotesize School of Cultural Heritage and Information Management, Shanghai University, Shanghai 200444, China\\
\footnotesize $^{2}$Hongzhiwei Technology (Shanghai) Co., Ltd., Shanghai 201206, China\\
\footnotesize $^{3}$Materials Genome Institute, Shanghai University, Shanghai 200444, China\\[4pt]
\footnotesize $^{\ast}$Corresponding authors: \texttt{shunbohu@shu.edu.cn} (S.H.); \texttt{thsu0407@gmail.com} (T.S.)%
}
\date{}

\begin{document}

\maketitle

\begin{abstract}
Conventional chain-of-states searches for minimum-energy paths (MEPs) require a large number of iterative updates for intermediate configurations on a potential energy surface (PES). Even when \textit{ab initio} quantum chemistry is replaced by machine learning force fields (MLFFs), reaction-by-reaction path iterations remain computationally demanding, limiting their scalability in high-throughput screening. Generative models have shown strong promise for accelerating transition-state (TS) discovery. Here, we introduce PathRefiner, a one-step reaction-path refinement model driven by physical drift fields without requiring pre-optimized MEPs or reference TS geometries, relying instead on first-order force signals from an external PES during training. At inference, given a rough geometric prior, PathRefiner outputs the entire refined pathway coordinates in a single forward pass without iterative optimization. On the Transition1x test set, PathRefiner lowers the barrier mean absolute error (MAE) from 2.634~eV for IDPP initial guesses to 0.336~eV with a mean TS-RMSD of 0.290~\AA{}, and the same model weights transfer directly to Linear (0.345~eV) and Geodesic (0.313~eV) priors without retraining, while also lowering the barrier MAE from 1.636~eV (IDPP) to 0.544~eV zero-shot on an external DORTS-1K out-of-distribution test set ($\le 10$ heavy atoms). When used to initialize downstream DFT transition-state optimizations, PathRefiner raises the convergence rate from 66.0\% (Linear), 85.0\% (IDPP), and 81.0\% (Drift-React) to 96.0\%, improves the valid TS rate (converged with a single imaginary frequency and $|\Delta E_{\mathrm{TS}}|\le 1$~kcal/mol) from 55.3\%, 76.0\%, and 69.7\% to 85.0\%, and cuts the median optimization steps across all 300 test reactions from 55.0 (Linear), 35.0 (IDPP), and 22.0 (Drift-React) to 13.5.
\end{abstract}

\section{Introduction}
\label{sec:introduction}

Locating transition pathways between metastable states on molecular potential energy surfaces (PESs) is central to understanding reaction mechanisms, estimating rate constants, and identifying competing reaction channels. A standard approach in computational chemistry is to find the minimum-energy path (MEP) and the associated transition state (TS). Classical chain-of-states methods discretize a pathway into a sequence of intermediate images and relax them iteratively on the PES. Representative algorithms include the nudged elastic band (NEB) method~\cite{jonsson1998neb}, climbing-image NEB (CI-NEB)~\cite{henkelman2000climbing}, string methods~\cite{weinan2002string,vandeneijnden2009revisiting,behn2011fsm}, and the growing string method (GSM)~\cite{zimmerman2013gsm}. Unlike zero-temperature MEP searches on a static PES, transition path ensemble methods~\cite{li2022time} sample path statistics and reactive fluxes at finite temperature to identify reaction coordinates and dynamical rate constants. More recently, neural network path parameterizations such as StringNET~\cite{han2026stringnet} and implicit neural representations (INR)~\cite{ramakrishnan2025implicit} have offered more flexible path representations, yet they still require a large number of quantum-chemical energy and force evaluations along the path, which limits their throughput in large-scale reaction screening.

The development of machine learning force fields (MLFFs) has provided a new approach to improving the efficiency of reaction path searches~\cite{smith2017ani,schutt2018schnet,unke2019physnet,linfengzhang2018end,batzner2022e,kristoftschutt2021equivariant,musaelian2023learning,philipptholke2022torchmd,unke2021spookynet,johannesgasteiger2020directional,johannesgasteiger2021gemnet,batatia2022mace}. By retaining quantum-chemical accuracy while accelerating energy and gradient calculations by orders of magnitude, MLFFs have been increasingly combined with NEB and string workflows for transition-state searches~\cite{mlip2026tsworkflow,li2024transition}. At the same time, datasets restricted to equilibrium structures are insufficient for modeling reactive regions. The release of reactive datasets such as Transition1x~\cite{schreiner2022transition} ($\sim$10,000 organic reaction pathways), Halo8~\cite{lee2025halo} ($\sim$19,000 halogen-containing pathways), and HORM~\cite{cui2025large} (1.84 million reactive Hessian matrices), together with general-purpose reactive MLFFs~\cite{ilyesbatatia2023foundation,davidpeterkovacs2023mace,zhang2026graph,yin2025alphanet,eliaslmann2025egret}, has markedly improved force-field generalization across complex reaction landscapes.

Direct neural network representation and generation of reaction pathways have also been actively explored~\cite{petersen2025pinnmep,ramakrishnan2025implicit}. Methods such as StringNET~\cite{han2026stringnet} and MEPIN~\cite{nam2025mepin} parameterize pathways as learned deviations from prior geometric interpolations and perform energy/flux variational optimization under an external PES without reference MEP trajectories. Meanwhile, generative frameworks based on diffusion models~\cite{kiyoungseong2024transition,hyukjunlim2026priori,duan2023accurate,darouich2026adaptive}, flow matching~\cite{tuo2026flow,duan2025optimal}, and Schr\"odinger bridges or stochastic optimal control~\cite{holdijk2023stochastic,sophiatang2025entangled,sanjeevraja2025action,hayashi2025generative,megias2025iterative} have been adapted to transition-path sampling. Because conventional flow and diffusion models typically require multi-step numerical integration at inference, Deng et al.\ proposed Drifting Models~\cite{deng2026generative}, which shift distributional evolution to the training phase by fitting stop-gradient drifting targets to enable one-step generation. Drift-React~\cite{remischlama2026drift} adapted this paradigm to single-step reaction-path generation using pre-optimized reference MEP structures as attractive targets. However, supervising solely on reference coordinates requires pre-computed MEP trajectories and treats all deviations purely geometrically, often overlooking steep energy walls near high-curvature saddle regions and leaving large single-point barrier errors.

Here we build on the fixed-point training principle of Drifting Models to develop PathRefiner, a single-step refinement operator for rapid reaction-path generation without pre-optimized reference MEPs or TS coordinate labels. During training, a frozen external PES offers energies and forces at the internal nodes of the generated path to construct a stop-gradient normal-drift surrogate objective. At inference, PathRefiner generates the refined pathway coordinates in a single forward pass without querying the teacher potential or performing iterative relaxation; when downstream applications require extracting a discrete TS initial guess, only a single parallel energy-only evaluation is performed along the generated internal images. On the Transition1x benchmark, we evaluate PathRefiner alongside geometric interpolations (Linear, IDPP, and Geodesic), reference-guided drifting (Drift-React), and online iterative optimization on the same potential (EqV2-NEB). We further examine its robustness across different initial path priors and discretization resolutions, and demonstrate its practical acceleration and convergence gains as an initial-guess generator for downstream DFT transition-state optimizations.

\section{Reaction Path Refinement via Physical Drift}
\label{sec:methods}

\subsection{Reaction Path Refinement Operator}
\label{sec:path_generation}

\begin{figure*}[t]
\centering
\includegraphics[width=0.98\textwidth]{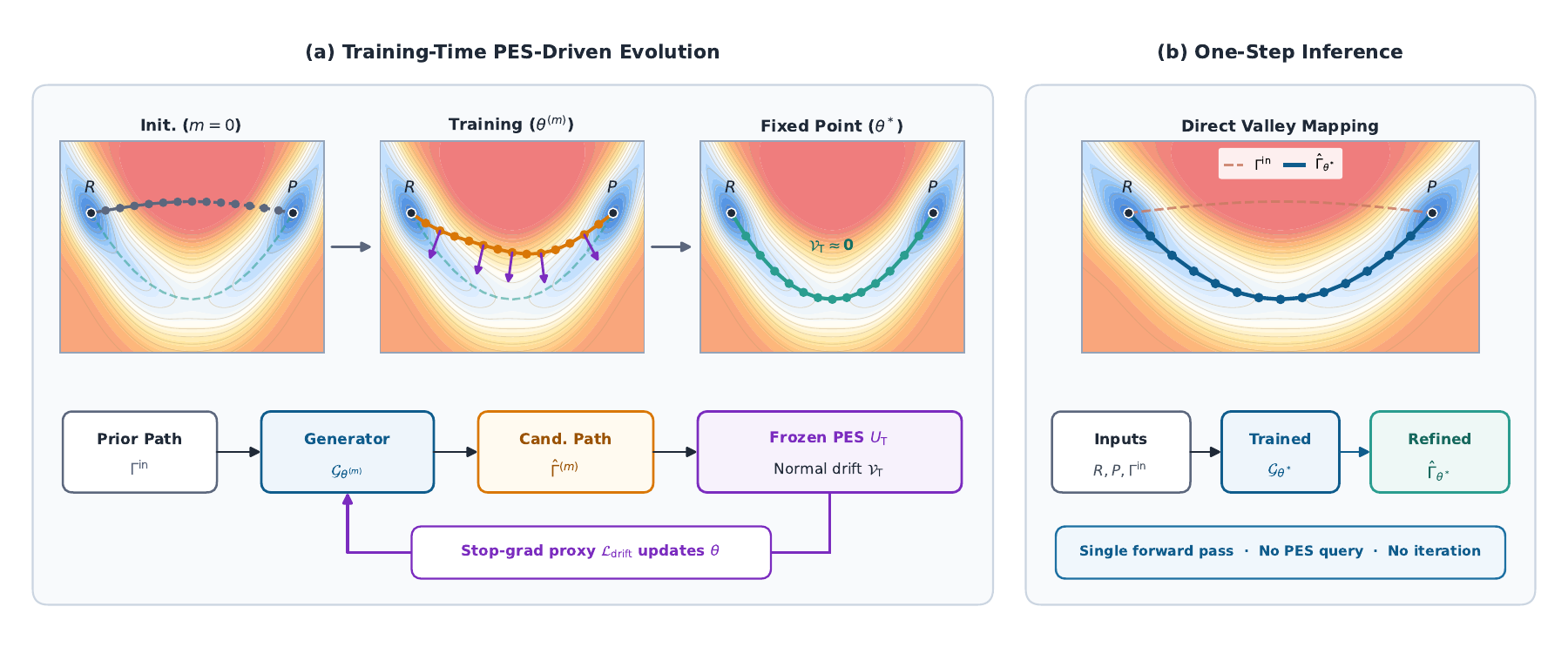}
\caption{Training and inference in PathRefiner. (a) During training, a frozen teacher potential $U_{\mathrm{T}}$ supplies the local normal drift field $\mathcal{V}_{\mathrm{T}}$ on the currently generated path, and a stop-gradient first-order surrogate loss $\mathcal{L}_{\mathrm{drift}}$ updates the network parameters to drive the pathway toward the reaction valley. (b) At inference, given a candidate prior path, a single forward pass produces the refined pathway coordinates without PES queries or path iterations.}
\label{fig:training_overview}
\end{figure*}

Reactant and product geometries specify the boundary conditions of a chemical reaction path, but they do not uniquely determine the intermediate configurations and the reaction channel. Classical chain-of-states (COS) algorithms, such as NEB~\cite{jonsson1998neb,henkelman2000climbing} and string methods~\cite{weinan2002string}, start from an initial guess pathway and iteratively relax the internal images on the PES toward the MEP. In this work, we learn the evolution from a candidate prior path to a refined path under fixed endpoints, amortizing local physical relaxation signals across reactions into a shared neural network. Once trained, the model outputs the refined pathway coordinates in a single forward pass without running iterative updates. Figure~\ref{fig:training_overview} summarizes the training and inference workflows.

Let $\mathbf{X}_R,\mathbf{X}_P\in\mathbb{R}^{n_b\times3}$ denote the reactant and product coordinates for a reaction $b$ with $n_b$ real atoms. Before constructing the path, we center both structures and use the Kabsch algorithm to rotate the product $\mathbf{X}_P$ into alignment with the reactant $\mathbf{X}_R$. A discrete pathway $\Gamma=(\mathbf{X}_0,\ldots,\mathbf{X}_{M-1})$ consists of $M$ images along strictly increasing reaction progress values $\mathbf{t}=(t_0,\ldots,t_{M-1})$ with $t_0=0$ and $t_{M-1}=1$, where $\mathcal{I}=\{1,\ldots,M-2\}$ indexes the $K=M-2$ internal images. Given an initial path $\Gamma^{\mathrm{in}}$ satisfying the fixed-endpoint boundary conditions ($\mathbf{X}_0=\mathbf{X}_R,\ \mathbf{X}_{M-1}=\mathbf{X}_P$), the operator produces a refined pathway while keeping both endpoints strictly fixed:
\begin{equation}
\hat\Gamma_\theta
=\mathcal{G}_\theta(\mathbf{X}_R,\mathbf{X}_P,\Gamma^{\mathrm{in}},\mathbf{t}),
\qquad
\hat{\mathbf{X}}_0=\mathbf{X}_R,\ \hat{\mathbf{X}}_{M-1}=\mathbf{X}_P.
\label{eq:generator}
\end{equation}
The input prior $\Gamma^{\mathrm{in}}$ can be constructed via linear interpolation $\mathbf{X}_i^{\mathrm{lin}}=(1-t_i)\mathbf{X}_R+t_i\mathbf{X}_P$, image-dependent pair potential (IDPP) interpolation~\cite{smidstrup2014improved}, or geodesic interpolation~\cite{zhu2019geodesic}. The model is trained using IDPP prior paths, whereas Linear and Geodesic priors are used at test time to evaluate compatibility across different priors. During training, the internal reaction progress values $(t_1,\ldots,t_{M-2})$ are randomly sampled from the minimum-gap-constrained simplex on $(0,1)$ satisfying $t_{k+1}-t_k\ge\Delta t_{\min}=0.02$. The model predicts coordinate updates only for the internal images; complete network equations and training hyperparameters are provided in Supplementary Information Section~S2 (Supplementary Figure~\ref{fig:si_architecture} and Supplementary Table~\ref{tab:si_hyperparams}).

\subsection{PES-Guided Local Drift Field}
\label{sec:teacher_drift}

In Drifting Models~\cite{deng2026generative}, Deng et al.\ shifted distributional evolution to the training loop: drift signals are evaluated on currently generated samples, and parameter updates drive the generator output toward the drifting target so that inference requires only a single step. Following this paradigm, we replace the sample-based attraction--repulsion drift field with a local normal-force field induced jointly by the external PES and the path tangent. Along an MEP, the component of the potential energy gradient orthogonal to the path tangent vanishes identically, providing a well-defined local relaxation direction.

\begin{figure}[t]
\centering
\includegraphics[width=0.62\textwidth]{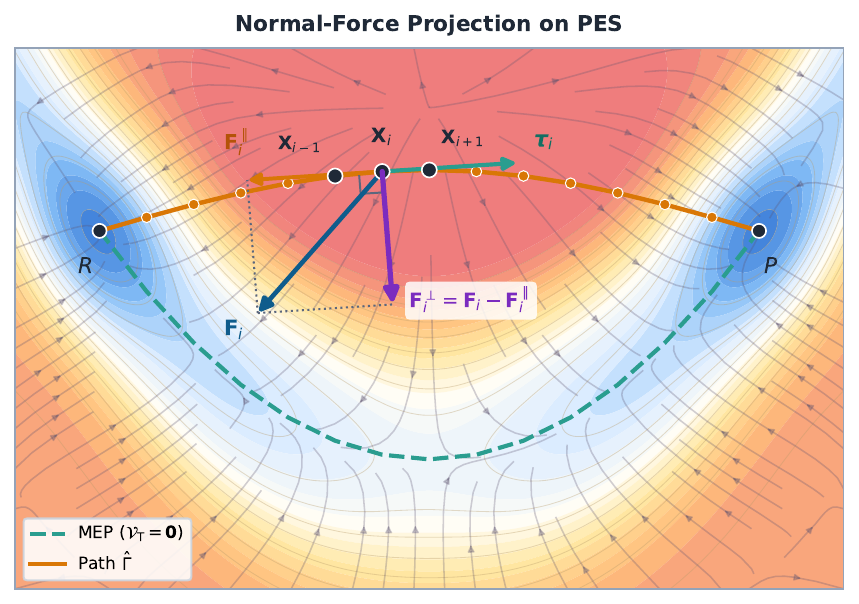}
\caption{Orthogonal normal-force projection on the PES. At an internal image $\mathbf{X}_i$, the component of the PES force $\mathbf{F}_i$ parallel to the path tangent ($\mathbf{F}_i^\parallel$) is removed, leaving only the orthogonal component $\mathbf{F}_i^\perp$ pointing toward the reaction valley to define the local drift field.}
\label{fig:normal_projection}
\end{figure}

Let $U_{\mathrm{T}}$ denote the frozen potential surface. For each internal image $i\in\mathcal{I}$ on the current path, the teacher evaluates the single-point energy $E_i=U_{\mathrm{T}}(\mathbf{X}_i)$ and atomic force $\mathbf{F}_i=-\nabla_{\mathbf{X}_i}U_{\mathrm{T}}$. To accommodate non-uniformly sampled progress grids $\mathbf{t}$, the local path tangent $\boldsymbol{\tau}_i\in\mathbb{R}^{n_b\times 3}$ at each internal image $i\in\mathcal{I}$ is estimated by the non-uniform three-point central difference:
\begin{equation}
\boldsymbol{\tau}_i
=
\frac{h_i^{+}}{h_i^{-}+h_i^{+}}\frac{\mathbf{X}_i-\mathbf{X}_{i-1}}{h_i^{-}}
+
\frac{h_i^{-}}{h_i^{-}+h_i^{+}}\frac{\mathbf{X}_{i+1}-\mathbf{X}_i}{h_i^{+}},
\qquad
h_i^{-}=t_i-t_{i-1},\quad h_i^{+}=t_{i+1}-t_i.
\label{eq:nonuniform_tangent}
\end{equation}
Projecting $\mathbf{F}_i$ onto the configuration subspace orthogonal to $\boldsymbol{\tau}_i$ (with the $3n_b$-dimensional Frobenius inner product $\langle\mathbf{A},\mathbf{B}\rangle=\sum_{u=1}^{n_b}\mathbf{A}_u\cdot\mathbf{B}_u$ and numerical safeguard $\varepsilon=10^{-12}$) yields the internal normal force that defines the local drift field $\mathcal{V}_{\mathrm{T}}$ (Figure~\ref{fig:normal_projection}):
\begin{equation}
\mathbf{F}_i^{\perp}
=
\mathbf{F}_i-
\frac{\langle\mathbf{F}_i,\boldsymbol{\tau}_i\rangle}
{\|\boldsymbol{\tau}_i\|^2+\varepsilon}
\boldsymbol{\tau}_i,
\qquad
\left[\mathcal{V}_{\mathrm{T}}(\Gamma)\right]_i
=
\begin{cases}
\mathbf{F}_i^\perp, & i\in\mathcal{I},\\
\mathbf{0}, & i=0,M-1.
\end{cases}
\label{eq:normal_force}
\end{equation}

This drift field depends only on the current generated pathway and the external PES, requiring neither reference MEP trajectories nor transition-state coordinate labels.

\subsection{Weighted Normal-Force Surrogate Loss}
\label{sec:drift_distillation}

During training, energy $E_i$ and normal force $\mathbf{F}_i^\perp$ are evaluated on the current generator output $\hat\Gamma_\theta$ and detached from the computational graph via the stop-gradient operator $\operatorname{sg}(\cdot)$ to construct the weighted normal-force surrogate loss:
\begin{equation}
\mathcal{L}_{\mathrm{drift}}(\theta)
=
\mathbb{E}_{\mathrm{batch}}\!\left[
\frac{1}{n_b}\sum_{i\in\mathcal{I}}\operatorname{sg}(w_i)
\Big(\operatorname{sg}(E_i)-\big\langle\operatorname{sg}(\mathbf{F}_i^\perp),\,\hat{\mathbf{X}}_{\theta,i}-\operatorname{sg}(\hat{\mathbf{X}}_{\theta,i})\big\rangle\Big)
\right],
\label{eq:drift_loss}
\end{equation}
where the image weights $w_i$ are assigned via a softmax over detached internal image energies to focus updates on the high-energy saddle region:
\begin{equation}
w_i=\frac{\exp\big(\operatorname{sg}(E_i)/T\big)}{\sum_{j\in\mathcal{I}}\exp\big(\operatorname{sg}(E_j)/T\big)},
\qquad T=0.2\,\mathrm{eV}.
\label{eq:energy_weights}
\end{equation}
Because $\operatorname{sg}(E_i)$, $\operatorname{sg}(\mathbf{F}_i^\perp)$, and $\operatorname{sg}(w_i)$ have zero parameter gradient, only the linear inner product term differentiates with respect to $\theta$ through $\hat{\mathbf{X}}_{\theta,i}$. At the current parameter iterate, Eq.~\eqref{eq:drift_loss} supplies the exact first-order parameter update direction along the weighted normal forces (see Supplementary Information Section~S1 for its gradient equivalence to one-step fixed-point regression), driving the generated pathway toward the reaction valley without second-order PES Hessian evaluations.

\subsection{Path Velocity Variance Regularization and Total Objective}
\label{sec:path_regularization}

To keep discrete images evenly distributed along the pathway and prevent image clustering, we penalize the variance of adjacent segment configuration speeds $s_k=\|\hat{\mathbf{X}}_{k+1}-\hat{\mathbf{X}}_k\|/(t_{k+1}-t_k)$ ($k\in\{0,\ldots,M-2\}$), yielding the total training objective:
\begin{equation}
\mathcal{L}(\theta)
=\mathcal{L}_{\mathrm{drift}}(\theta)
+\lambda_{\mathrm{vel}}\,\mathbb{E}_{\mathrm{batch}}\!\left[\frac{1}{n_b}\operatorname{Var}_k(s_k)\right],
\qquad \lambda_{\mathrm{vel}}=0.1.
\label{eq:total_loss}
\end{equation}

\section{Experimental Results}
\label{sec:results}

\subsection{Dataset and Evaluation Protocol}
\label{sec:results_protocol}

We evaluate PathRefiner on the Transition1x dataset~\cite{schreiner2022transition}, which comprises small-molecule organic reaction pathways computed at the $\omega$B97X/6-31G(d) level of theory for systems containing up to seven C, N, and O heavy atoms. Both training-time drift supervision and post-generation energy and force evaluations use a pretrained EquiformerV2 potential~\cite{yilunliao2023equiformerv,cui2025large}. Out of the 10,073 converged reactions in Transition1x, 5 outlier reactions where the EquiformerV2 potential exhibits extreme transition-state single-point energy errors exceeding $1\,\mathrm{eV}$ ($|E_{\mathrm{EqV2}}(\mathrm{TS})-E_{\mathrm{DFT}}(\mathrm{TS})|>1\,\mathrm{eV}$) were excluded prior to partitioning, yielding 10,068 reactions divided into 8,054 training, 1,007 validation, and 1,007 test reactions (8:1:1 split).

PathRefiner is trained on IDPP initial paths with stochastic weight averaging (SWA)~\cite{izmailov2018averaging} applied over the late training epochs, using $M=15$ discrete images by default. While pathway coordinate refinement itself requires no PES evaluations, benchmarking transition-state accuracy and barrier heights requires selecting a discrete candidate transition state from each generated pathway. To do so, we perform a single parallel, gradient-free energy evaluation across the internal images $i\in\mathcal{I}$ using the frozen EquiformerV2 potential and select the highest-energy internal image $i^\star=\arg\max_{i\in\mathcal{I}}U_{\mathrm{T}}(\hat{\mathbf{X}}_i)$ as the candidate transition state. Geometric accuracy is measured by the Kabsch-aligned root-mean-square deviation normalized by the atom count $n_b$ (TS-RMSD). Defining the MLFF-evaluated predicted barrier height as $\Delta E_{\mathrm{pred}}^\ddagger=U_{\mathrm{T}}(\hat{\mathbf{X}}_{i^\star})-U_{\mathrm{T}}(\mathbf{X}_R)$ and the dataset DFT reference barrier height as $\Delta E_{\mathrm{ref}}^\ddagger=E_{\mathrm{TS}}^{\mathrm{DFT}}-E_R^{\mathrm{DFT}}$, barrier accuracy is quantified by the mean absolute error (MAE) and median of the absolute barrier error $|\Delta E^\ddagger|=|\Delta E_{\mathrm{pred}}^\ddagger-\Delta E_{\mathrm{ref}}^\ddagger|$. Table~\ref{tab:idpp_split_metrics} summarizes performance across the three dataset splits (where the 1,000-reaction training subset is drawn uniformly without replacement using fixed random seed 42): on the held-out test set, PathRefiner achieves a barrier MAE of 0.3356~eV (median 0.1736~eV) and a mean TS-RMSD of 0.2901~\AA{} (median 0.2306~\AA{}).

\begin{table}[htbp]
\centering
\caption{PathRefiner performance across Transition1x dataset splits.}
\label{tab:idpp_split_metrics}
\begin{tabular}{lccccc}
\toprule
 & & \multicolumn{2}{c}{Barrier Error $|\Delta E^\ddagger|$ (eV) $\downarrow$} & \multicolumn{2}{c}{TS-RMSD (\AA) $\downarrow$} \\
\cmidrule(lr){3-4}\cmidrule(lr){5-6}
Split & Reactions & MAE & Median & Mean & Median \\
\midrule
Train subset & 1000 & 0.2171 & 0.1180 & 0.2770 & 0.2089 \\
Validation   & 1007 & 0.3418 & 0.1591 & 0.2817 & 0.2194 \\
Test         & 1007 & 0.3356 & 0.1736 & 0.2901 & 0.2306 \\
\bottomrule
\end{tabular}
\end{table}

\subsection{Transition1x Benchmark Comparison}
\label{sec:results_testsets}

\begin{figure*}[t]
\centering
\includegraphics[width=0.96\textwidth]{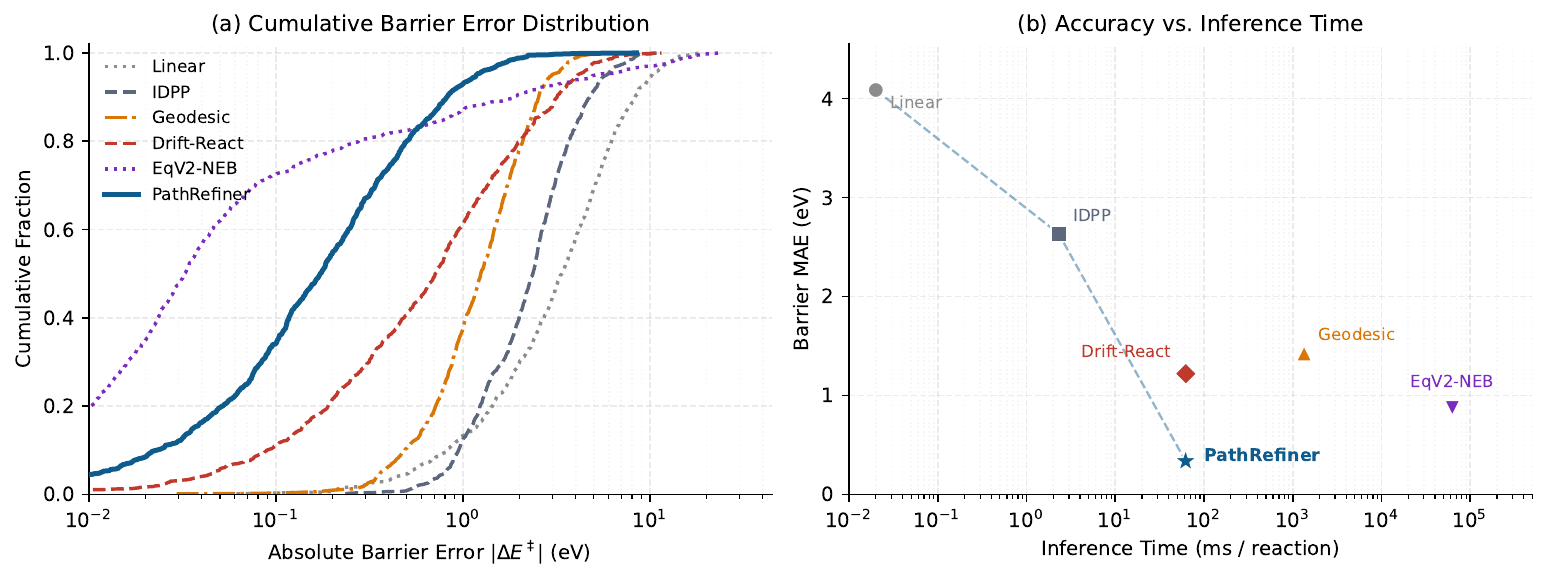}
\caption{Error distributions and computational efficiency across baseline methods on the Transition1x test set. (a) Empirical cumulative distribution of absolute barrier errors $|\Delta E^\ddagger|$; (b) Pareto trade-off between barrier MAE and per-reaction pathway generation time.}
\label{fig:ts1x_benchmark}
\end{figure*}

Table~\ref{tab:ts1x_comparison} and Figure~\ref{fig:ts1x_benchmark} compare PathRefiner against geometric interpolations (Linear, IDPP, and Geodesic), reference-coordinate-supervised Drift-React~\cite{remischlama2026drift}, and online iterative NEB on the same EquiformerV2 potential (EqV2-NEB).

\begin{table}[t]
\centering
\caption{Quantitative comparison of barrier accuracy, TS-RMSD, and path generation time on the Transition1x test set.}
\label{tab:ts1x_comparison}
\begin{tabular}{lcccc}
\toprule
Method & $|\Delta E^\ddagger|$ MAE (eV) $\downarrow$ & Median (eV) $\downarrow$ & TS-RMSD (\AA) $\downarrow$ & Time (ms/rxn) $\downarrow$ \\
\midrule
Linear & 4.0862 & 3.3762 & 0.4227 & \textbf{0.02} \\
IDPP & 2.6342 & 2.3635 & 0.4248 & 2.3 \\
Geodesic & 1.4253 & 1.2440 & 0.3518 & $1.34\times10^3$ \\
Drift-React & 1.2195 & 0.7125 & \textbf{0.2446} & 62.3 \\
EqV2-NEB$^{\dagger}$ & 0.8725 & \textbf{0.0324} & 0.4483 & $6.28\times10^4$ \\
PathRefiner & \textbf{0.3356} & 0.1736 & 0.2901 & 62.0 \\
\bottomrule
\end{tabular}
\\[4pt]
{\footnotesize $^{\dagger}$EqV2-NEB is evaluated over the 953 completed test reactions (54 of 1,007 aborted due to geometric degeneracy; Supplementary Table~\ref{tab:si_eqv2_neb}).}
\end{table}

Purely geometric interpolations construct initial guesses from interatomic distances alone without accounting for the steep energy penalties caused by bond stretching or steric clashes, leaving barrier MAEs of 1.43--4.09~eV across Linear, IDPP, and Geodesic paths. Drift-React, which trains a single-step generator by attracting paths directly toward reference MEP coordinates, achieves a lower average TS-RMSD (0.2446~\AA{}), but its barrier MAE remains high at 1.2195~eV (median 0.7125~eV). By contrast, PathRefiner is guided by physical PES forces during training: while maintaining a 0.2901~\AA{} TS geometric accuracy, it reduces the barrier MAE by 72.5\% relative to Drift-React down to 0.3356~eV (median 0.1736~eV), shifting the cumulative error distribution curve markedly to the left across the entire error range (Figure~\ref{fig:ts1x_benchmark}a). Notably, PathRefiner exhibits a slightly higher mean TS-RMSD (0.2901~\AA{}) than reference-supervised Drift-React (0.2446~\AA{}), which stems from two factors. First, the PES is steep along stiff bond-stretching coordinates at the reaction center yet relatively flat along low-stiffness conformational soft modes; driven by energy-weighted normal forces, PathRefiner prioritizes eliminating high-energy stiff-mode clashes rather than matching soft-mode displacements. Second, because the PES energy and forces are invariant to permutations of chemically equivalent atoms (such as $120^\circ$ rotations of methyl hydrogens), force-guided relaxation can reach energetically equivalent rotamers whose fixed-index Kabsch alignment inflates the apparent TS-RMSD without introducing any barrier error (see Supplementary Information Section~S5 for graph-automorphism-invariant alignment results and representative methyl-rotation examples).

Among the 953 test reactions completed within its 200-step budget, the online iterative baseline EqV2-NEB converges on only 55.8\% of reactions (with another 54 reactions aborting due to geometric degeneracy during potential evaluations; see Supplementary Information Section~S4). Although the converged subset reaches a low barrier MAE of 0.0402~eV (Supplementary Table~\ref{tab:si_eqv2_neb}) and yields a low overall median error (0.0324~eV), unrelaxed trajectories in the unconverged subset produce a high-error tail in Figure~\ref{fig:ts1x_benchmark}a, raising the overall barrier MAE to 0.8725~eV and the mean TS-RMSD to 0.4483~\AA{} at an average runtime of $6.28\times10^4$~ms per reaction. By distilling force-field relaxation rules into the network parameters, PathRefiner eliminates inference-time PES queries and iterative updates during pathway generation, completing coordinate refinement in 62.0~ms per reaction (see Supplementary Information Section~S2, Supplementary Tables~\ref{tab:si_hyperparams} and~\ref{tab:si_ablation_weights}, for architecture, training details, and prior/SWA comparisons).

\subsection{Generalization Across Initial Priors and Discretization Resolutions}
\label{sec:results_resolution}

Table~\ref{tab:prior_and_resolution} reports the test performance of PathRefiner when evaluated across Linear, IDPP, and Geodesic initial path priors and across varying path discretization resolutions.

\begin{table}[t]
\centering
\caption{PathRefiner performance across initial priors and discretization resolutions on the Transition1x test set.}
\label{tab:prior_and_resolution}
\begin{tabular}{llccc}
\toprule
Experiment & Method / Setting & $|\Delta E^\ddagger|$ MAE (eV) $\downarrow$ & Median (eV) $\downarrow$ & TS-RMSD (\AA) $\downarrow$ \\
\midrule
\multirow{3}{*}{Prior path}
 & Linear    & 0.3454 & 0.1715 & 0.2924 \\
 & IDPP      & 0.3356 & 0.1736 & 0.2901 \\
 & Geodesic  & \textbf{0.3130} & \textbf{0.1675} & \textbf{0.2874} \\
\midrule
\multirow{4}{*}{Resolution}
 & 10  & 0.3399 & \textbf{0.1643} & 0.2925 \\
 & 15  & \textbf{0.3356} & 0.1736 & 0.2901 \\
 & 20  & 0.3552 & 0.1882 & 0.2893 \\
 & 30  & 0.3845 & 0.2153 & \textbf{0.2891} \\
\bottomrule
\end{tabular}
\end{table}

\begin{figure*}[t]
\centering
\includegraphics[width=0.96\textwidth]{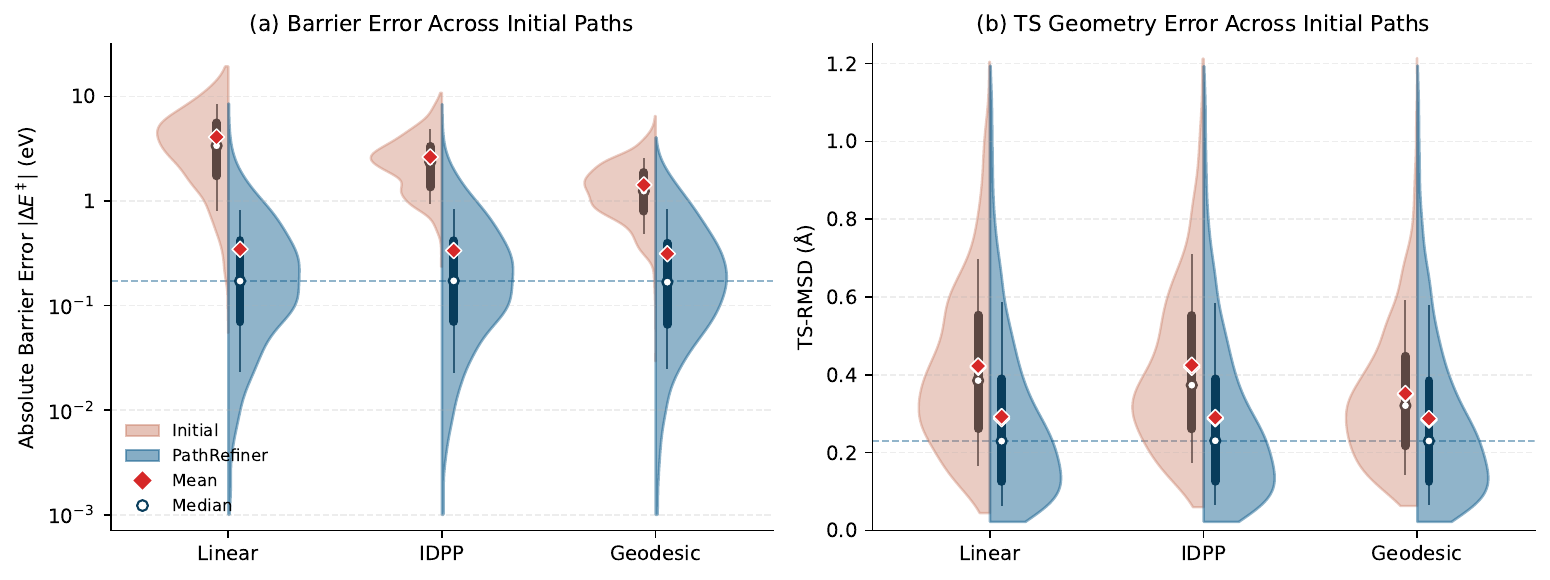}
\caption{Error distributions of Linear, IDPP, and Geodesic pathways before and after PathRefiner refinement. (a) Absolute barrier error $|\Delta E^\ddagger|$; (b) TS-RMSD.}
\label{fig:prior_comparison_violins}
\end{figure*}

\begin{figure*}[t]
\centering
\includegraphics[width=0.94\textwidth]{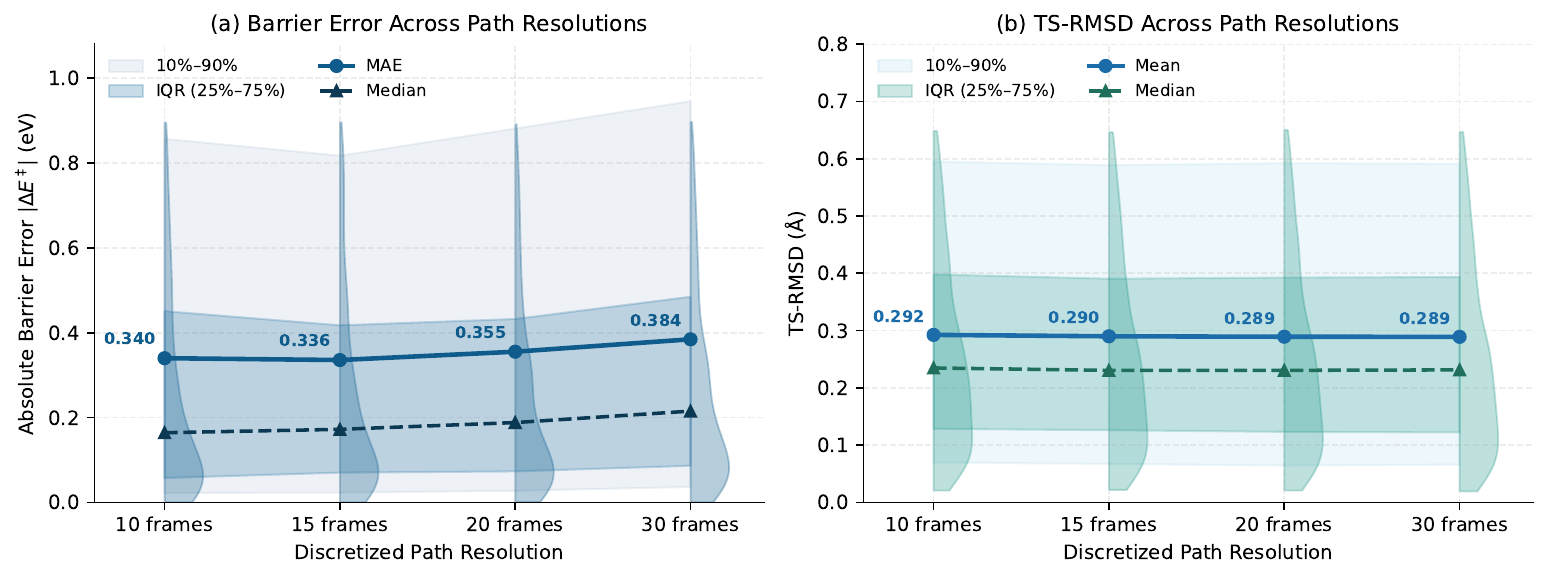}
\caption{Quantile bands and error distributions of PathRefiner across path discretization resolutions. (a) Absolute barrier error $|\Delta E^\ddagger|$ quantiles, MAE, and median vs.\ frame count; (b) TS-RMSD quantile bands, mean, and median vs.\ frame count.}
\label{fig:resolution_violins}
\end{figure*}

As shown in the upper block of Table~\ref{tab:prior_and_resolution} and Figure~\ref{fig:prior_comparison_violins}, the unrefined Linear, IDPP, and Geodesic interpolations differ substantially in initial quality, spanning barrier MAEs of 1.43--4.09~eV and mean TS-RMSDs of 0.35--0.42~\AA{}. After a single forward pass through PathRefiner, the barrier MAEs for all three priors decrease into a narrow band of 0.31--0.35~eV (medians 0.1675--0.1736~eV), and the mean TS-RMSDs converge to 0.2874--0.2924~\AA{}, with a consistent downward shift across all three distributions. Unlike deviation-learning approaches that must be trained separately for a fixed interpolation baseline (such as MEPIN-L and MEPIN-G~\cite{nam2025mepin}), PathRefiner is trained solely on IDPP yet contracts widely disparate initial paths into the same low-energy region, demonstrating that it learns a prior-agnostic geometric refinement operator driven by intermediate configurations rather than memorizing fixed residuals tied to a single baseline (whole-path normal-force residuals and inference-time fixed-point self-iteration stability are further verified in Supplementary Information Section~S5, Supplementary Tables~\ref{tab:si_fperp} and~\ref{tab:si_self_iter}).

The lower block of Table~\ref{tab:prior_and_resolution} and Figure~\ref{fig:resolution_violins} examine zero-shot transfer across path resolutions from 10 to 30 frames. Across this range, the mean TS-RMSD remains stable between 0.2891 and 0.2925~\AA{}, confirming that geometric accuracy is preserved under changes in grid density. As the discretization is refined to 20 and 30 frames, selecting the discrete maximum-energy image is slightly more susceptible to local high-energy fluctuations along the curve, causing a modest increase in barrier MAE from 0.3356~eV at 15 frames to 0.3845~eV at 30 frames, which reflects the steep sensitivity of single-point energies to subtle coordinate variations near the barrier (see also the 50-frame evaluation in Supplementary Table~\ref{tab:si_fperp} and representative multi-resolution energy profiles in Supplementary Figure~\ref{fig:si_profile_vmd}).

\subsection{Downstream Transition-State Optimization}
\label{sec:results_downstream_ts}

\begin{figure*}[t]
\centering
\includegraphics[width=0.96\textwidth]{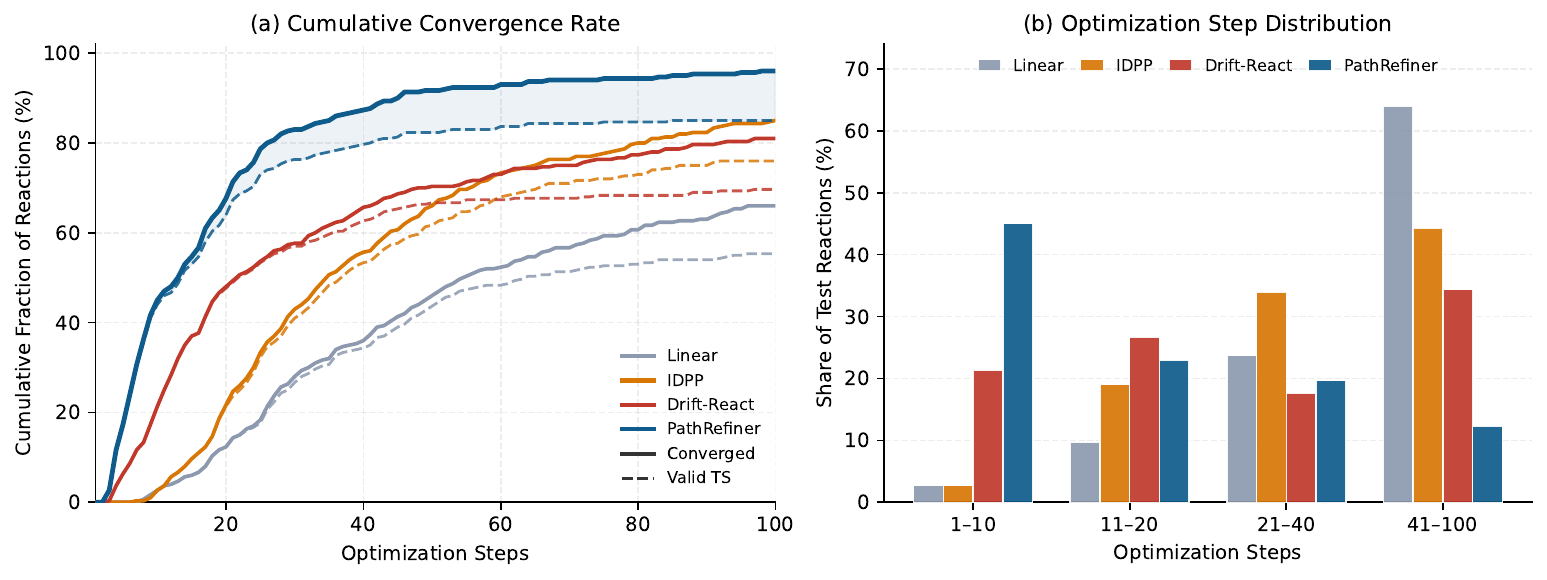}
\caption{Downstream ORCA OptTS performance across 300 test reactions. (a) Cumulative convergence rate and valid TS rate (single imaginary frequency and $|\Delta E_{\mathrm{TS}}|\le 1$~kcal/mol) as a function of optimization steps; (b) optimization step count distribution across all 300 test reactions.}
\label{fig:downstream_orca}
\end{figure*}

To assess practical utility in quantum-chemical workflows, we randomly sampled 300 test reactions and extracted initial transition-state guesses as the highest-energy internal image from 20-frame Linear, IDPP, and PathRefiner pathways as well as 15-frame Drift-React pathways (trained on the same Transition1x split) via a single parallel, gradient-free EquiformerV2 single-point energy scan, and performed DFT transition-state optimizations (\texttt{OptTS}) in ORCA~\cite{neese2022software} at the $\omega$B97X/6-31G(d) level (computational details and converged-subset analyses in Supplementary Information Section~S3 and Supplementary Table~\ref{tab:si_orca_paired}). Prior to iterative optimization, the initial-guess barrier MAE ($\text{Init.\ MAE}$) is recorded from this single-point EquiformerV2 scan across the 300 sampled pathways. An optimization is counted as a valid TS if it converges with a single imaginary frequency and the final optimized single-point DFT energy agrees with the reference transition state within $|\Delta E_{\mathrm{TS}}|=|E_{\mathrm{opt}}^{\mathrm{DFT}}-E_{\mathrm{TS,ref}}^{\mathrm{DFT}}|\le 1$~kcal/mol (frequency verification confirmed that all converged optimizations possess exactly one imaginary frequency). Results are summarized in Table~\ref{tab:downstream_orca} and Figure~\ref{fig:downstream_orca}.

\begin{table}[t]
\centering
\caption{Downstream ORCA $\omega$B97X/6-31G(d) OptTS transition-state optimization performance on 300 test reactions.}
\label{tab:downstream_orca}
\begin{tabular}{lccccc}
\toprule
 & & & & \multicolumn{2}{c}{Opt. Steps $\downarrow$} \\
\cmidrule(lr){5-6}
Method & Init. MAE (eV) $\downarrow$ & Conv. (\%) $\uparrow$ & Valid TS (\%) $\uparrow$ & Mean & Median \\
\midrule
Linear      & 4.2106 & 66.0 & 55.3 & 61.13 & 55.0 \\
IDPP        & 2.5541 & 85.0 & 76.0 & 46.19 & 35.0 \\
Drift-React & 1.3429 & 81.0 & 69.7 & 39.62 & 22.0 \\
PathRefiner & \textbf{0.3481} & \textbf{96.0} & \textbf{85.0} & \textbf{20.49} & \textbf{13.5} \\
\bottomrule
\end{tabular}
\end{table}

Prior to geometry optimization, the initial TS guesses extracted from Linear, IDPP, Drift-React, and PathRefiner pathways exhibit barrier MAEs ($\text{Init.\ MAE}$) of 4.2106~eV, 2.5541~eV, 1.3429~eV, and 0.3481~eV, respectively, consistent with the full test-set trends. When passed to ORCA \texttt{OptTS}, although Drift-React converges relatively quickly on easy reactions within the first 50 steps, geometric distortions on challenging cases pull its final convergence rate down to 81.0\% and valid TS rate to 69.7\%, falling below even the physics-free IDPP baseline (85.0\% convergence and 76.0\% valid TS). By contrast, PathRefiner increases the convergence rate to 96.0\% and the valid TS rate to 85.0\%.

In terms of computational cost (Figure~\ref{fig:downstream_orca}), across all 300 test reactions PathRefiner reduces the median number of optimization steps from 55.0 (Linear), 35.0 (IDPP), and 22.0 (Drift-React) to 13.5 (reductions of 75.5\%, 61.4\%, and 38.6\%, respectively), while lowering the mean step count from 61.13, 46.19, and 39.62 to 20.49 steps (cutting total DFT evaluation steps by 66.5\%, 55.6\%, and 48.3\%, respectively, from 18,338, 13,858, and 11,887 to 6,147). Notably, 45.0\% of all PathRefiner-initialized optimizations complete within 10 steps (versus 21.3\% for Drift-React and 2.7\% for IDPP and Linear). For the small fraction of reactions that fail to recover the reference transition state (4.0\% unconverged and 11.0\% converged with $|\Delta E_{\mathrm{TS}}|>1$~kcal/mol), two mechanisms are primarily responsible: first, normal-force gradient directions across diverse reactions can conflict during shared-parameter mini-batch training, biasing the relaxation forces on outlier reactions so that the predicted guess falls outside the target TS basin; second, on complex multi-channel potential energy surfaces, local saddle-point optimization can slip into adjacent competing reaction channels or alternative conformer transition states with distinct energies.

\subsection{Out-of-Distribution Cross-Dataset Generalization}
\label{sec:results_ood_dorts}

To evaluate zero-shot transferability across unseen reaction chemical spaces and larger molecular sizes, we directly apply the PathRefiner checkpoint trained solely on Transition1x ($\le 7$ heavy atoms, $\omega$B97X/6-31G(d)) without any fine-tuning to the external DORTS-1K benchmark~\cite{ren2026reactive}, whose reference transition states are optimized with ORCA at the $\omega$B97M-V/def2-TZVP level. From the 836 DFT-validated reactions in DORTS-1K, we select all reactions containing only C, H, N, and O atoms that have paired reactant/product IRC endpoints and at most 10 heavy atoms, yielding 141 out-of-distribution test reactions (comprising 23 reactions within the training-size regime of 1--7 heavy atoms and 118 size-extrapolative reactions with 8--10 heavy atoms). All 15-image pathways are scored using the accompanying DeePEST-OS MACE potential trained at the matching $\omega$B97M-V/def2-TZVP level~\cite{ren2026reactive}, while geometric accuracy is measured by Kabsch-aligned TS-RMSD relative to the DFT TS structure. The results are summarized in Table~\ref{tab:dorts_ood}.

\begin{table}[t]
\centering
\caption{Zero-shot out-of-distribution evaluation on pure-CHNO reactions from DORTS-1K.}
\label{tab:dorts_ood}
\begin{tabular}{llccc}
\toprule
 & & \multicolumn{2}{c}{$|\Delta E^\ddagger|$ (eV) $\downarrow$} & \\
\cmidrule(lr){3-4}
Subset & Method & MAE & Median & TS-RMSD (\AA) $\downarrow$ \\
\midrule
\multirow{4}{*}{1--7 heavy ($N=23$)}
 & Linear               & 2.3632 & 1.3945 & \textbf{0.3023} \\
 & IDPP                 & 1.4400 & 1.2500 & 0.3198 \\
 & PathRefiner (Linear) & 0.2161 & 0.1592 & 0.3113 \\
 & PathRefiner (IDPP)   & \textbf{0.2141} & \textbf{0.1543} & 0.3112 \\
\midrule
\multirow{4}{*}{8--10 heavy ($N=118$)}
 & Linear               & 2.6112 & 2.1982 & 0.3521 \\
 & IDPP                 & 1.6742 & 1.6250 & 0.3554 \\
 & PathRefiner (Linear) & 0.6082 & \textbf{0.4634} & \textbf{0.3440} \\
 & PathRefiner (IDPP)   & \textbf{0.6080} & \textbf{0.4634} & \textbf{0.3440} \\
\midrule
\multirow{4}{*}{All $\le 10$ heavy ($N=141$)}
 & Linear               & 2.5707 & 2.1553 & 0.3440 \\
 & IDPP                 & 1.6360 & 1.5850 & 0.3496 \\
 & PathRefiner (Linear) & 0.5443 & 0.4102 & \textbf{0.3386} \\
 & PathRefiner (IDPP)   & \textbf{0.5437} & \textbf{0.4072} & \textbf{0.3386} \\
\bottomrule
\end{tabular}
\end{table}

As shown in Table~\ref{tab:dorts_ood}, across all 141 out-of-distribution reactions with $\le 10$ heavy atoms, zero-shot PathRefiner lowers the barrier MAE from 2.5707~eV (Linear) and 1.6360~eV (IDPP) to 0.5437~eV (reducing the median error from 1.5850~eV to 0.4072~eV). Stratified by molecular size, PathRefiner attains a barrier MAE of 0.2141~eV (median 0.1543~eV) on the 1--7 heavy-atom subset ($N=23$) within the training scale ceiling, and maintains 0.6080~eV MAE (median 0.4634~eV vs.\ 1.6250~eV for IDPP) under moderate size extrapolation to 8--10 heavy atoms ($N=118$). Furthermore, prior-agnostic convergence persists out-of-distribution: both Linear and IDPP inputs converge to virtually identical refined errors (0.5443 vs.\ 0.5437~eV MAE; both 0.3386~\AA{} mean TS-RMSD), confirming that the learned local relaxation operator transfers effectively across chemical spaces, though its error gradually increases when extrapolating to larger molecular sizes. However, for reactions with 11--15 heavy atoms, the barrier MAE improvement over IDPP becomes marginal (1.8363 vs.\ 1.9343~eV, although the median error still decreases from 1.9668 to 0.9102~eV). For systems with more than 15 heavy atoms, PathRefiner performs worse than IDPP, indicating limited extrapolation to molecular sizes well beyond the training range (Supplementary Table~\ref{tab:si_dorts_full}).

\section{Conclusion}
\label{sec:conclusion}

Building on the Drifting Models paradigm, we have developed PathRefiner, a single-step reaction-path refinement operator driven by first-order forces from an external potential energy surface. By constructing a stop-gradient normal-drift surrogate objective from a frozen teacher potential during training, PathRefiner outputs complete refined pathway coordinates in a single forward pass at inference without PES queries or iterative relaxation. On the Transition1x test set, PathRefiner lowers the barrier MAE from 2.6342~eV (IDPP) to 0.3356~eV, outperforming reference-coordinate-supervised Drift-React (1.2195~eV) while avoiding the 55.8\% completed-set convergence ceiling (52.8\% overall) and tens-of-seconds runtime of online EqV2-NEB. The trained operator generalizes across Linear, IDPP, and Geodesic initial priors as well as varying discretization resolutions, and in zero-shot out-of-distribution evaluation on DORTS-1K ($\le 10$ heavy atoms, 141 reactions) reduces the barrier MAE from 1.6360~eV (IDPP) to 0.5437~eV without retraining. In downstream DFT transition-state optimizations, PathRefiner initial guesses lift the \texttt{OptTS} convergence rate to 96.0\% and the valid TS rate to 85.0\% while compressing the median optimization steps across all 300 reactions to 13.5, offering a practical accelerator for high-throughput transition-state discovery.

Several limitations remain to be addressed in future work. First, because network parameters are shared across diverse reactions in mini-batch training, gradient directions induced by normal forces from different reaction types can partially conflict, causing residual bias on a subset of reactions. Second, vanishing normal force is only a necessary stationarity condition; on complex multi-channel potential energy surfaces, memoryless first-order updates can still become trapped in local fixed points corresponding to unintended reaction channels. Incorporating historical momentum into the training-time path evolution could help trajectories traverse shallow barriers and local stationary traps, further improving global convergence on complex reactive landscapes. Third, as shown in the DORTS-1K extrapolation analysis, a model trained solely on small C/H/N/O reactions ($\le 7$ heavy atoms) exhibits degraded accuracy on significantly larger systems ($>10$ heavy atoms), motivating future scaling to broader chemical spaces and larger reactive datasets.

\section*{Code Availability}
The source code for PathRefiner is available at \url{https://github.com/perpytt/pathrefiner}.

\clearpage
\section*{Supporting Information}
\providecommand{\theHtable}{}
\renewcommand{\theHtable}{S\arabic{table}}
\providecommand{\theHfigure}{}
\renewcommand{\theHfigure}{S\arabic{figure}}
\providecommand{\theHequation}{}
\renewcommand{\theHequation}{S\arabic{equation}}
\label{sec:supplementary_information}

\setcounter{table}{0}
\renewcommand{\thetable}{S\arabic{table}}
\setcounter{figure}{0}
\renewcommand{\thefigure}{S\arabic{figure}}
\setcounter{equation}{0}
\renewcommand{\theequation}{S\arabic{equation}}

\subsection*{S1. Gradient Equivalence Between the Weighted Drift Surrogate and One-Step Moving-Target Regression}
\label{sec:si_drift_derivation}

This section establishes the exact first-order gradient equivalence between the weighted normal-force surrogate loss used in the main text (Eq.~\eqref{eq:drift_loss}) and the one-step fixed-point regression objective in path space. Consider a mini-batch of $B$ reactions indexed by $b\in\{1,\dots,B\}$, where reaction $b$ contains $n_b$ real atoms and $K=M-2$ internal images ($i\in\mathcal{I}=\{1,\dots,K\}$) between fixed reactant and product endpoints. Under the continuous path relaxation flow $\mathrm{d}\Gamma/\mathrm{d}s=\mathcal{V}_{\mathrm{T}}(\Gamma)$ induced by the frozen teacher potential $U_{\mathrm{T}}$, a minimum-energy path satisfies the normal stationarity condition $\mathcal{V}_{\mathrm{T}}(\Gamma^\star)=\mathbf{0}$.

At the $m$-th parameter iterate $\theta^{(m)}$, let $\hat{\mathbf{X}}_{bi}^{(m)}=\hat{\mathbf{X}}_{\theta^{(m)},bi}$ denote the internal image coordinates produced by the generator, and let $E_{bi}^{(m)}$, $\mathbf{F}_{bi}^{\perp(m)}$ (Eq.~\eqref{eq:normal_force}), and $w_{bi}^{(m)}$ (Eq.~\eqref{eq:energy_weights}) denote the corresponding single-point energy, orthogonal normal force, and normalized energy weight evaluated by the teacher potential. Introducing an explicit Euler step size $\eta>0$ and the stop-gradient operator $\operatorname{sg}(\cdot)$ yields the one-step moving target $\hat{\mathbf{X}}_{bi}^{(m)}+\eta\mathbf{F}_{bi}^{\perp(m)}$ and the associated energy-weighted fixed-point regression loss:
\begin{equation}
\mathcal{L}_{\mathrm{FP}}^{(m)}(\theta)
=\frac{1}{2B}\sum_{b=1}^{B}\frac{1}{n_b}\sum_{i\in\mathcal{I}}
\operatorname{sg}\!\left(w_{bi}^{(m)}\right)\left\|\hat{\mathbf{X}}_{\theta,bi}-\operatorname{sg}\!\left(\hat{\mathbf{X}}_{bi}^{(m)}+\eta\mathbf{F}_{bi}^{\perp(m)}\right)\right\|^2.
\label{eq:si_fp_loss}
\end{equation}
To analyze the first-order behavior of $\mathcal{L}_{\mathrm{FP}}^{(m)}(\theta)$ in a neighborhood of $\theta^{(m)}$, we define the coordinate displacement relative to the current iterate:
\begin{equation}
\Delta\mathbf{X}_{\theta,bi}\triangleq\hat{\mathbf{X}}_{\theta,bi}-\operatorname{sg}\!\left(\hat{\mathbf{X}}_{bi}^{(m)}\right),
\label{eq:si_displacement}
\end{equation}
which vanishes identically at the expansion point, $\left.\Delta\mathbf{X}_{\theta,bi}\right|_{\theta=\theta^{(m)}}=\mathbf{0}$. Substituting Eq.~\eqref{eq:si_displacement} into Eq.~\eqref{eq:si_fp_loss} and expanding the squared Euclidean norm gives the exact three-term decomposition:
\begin{align}
\mathcal{L}_{\mathrm{FP}}^{(m)}(\theta)
&=\frac{\eta^2}{2B}\sum_{b=1}^{B}\frac{1}{n_b}\sum_{i\in\mathcal{I}}\operatorname{sg}\!\left(w_{bi}^{(m)}\right)\left\|\operatorname{sg}\!\left(\mathbf{F}_{bi}^{\perp(m)}\right)\right\|^2 \nonumber\\
&\quad-\frac{\eta}{B}\sum_{b=1}^{B}\frac{1}{n_b}\sum_{i\in\mathcal{I}}\operatorname{sg}\!\left(w_{bi}^{(m)}\right)
\left\langle\operatorname{sg}\!\left(\mathbf{F}_{bi}^{\perp(m)}\right),\Delta\mathbf{X}_{\theta,bi}\right\rangle \nonumber\\
&\quad+\frac{1}{2B}\sum_{b=1}^{B}\frac{1}{n_b}\sum_{i\in\mathcal{I}}\operatorname{sg}\!\left(w_{bi}^{(m)}\right)\|\Delta\mathbf{X}_{\theta,bi}\|^2.
\label{eq:si_exact_three_terms}
\end{align}
Differentiating Eq.~\eqref{eq:si_exact_three_terms} with respect to $\theta$ at $\theta=\theta^{(m)}$: the first term depends only on the detached quantities $\mathbf{F}_{bi}^{\perp(m)}$ and $w_{bi}^{(m)}$ and therefore has zero parameter gradient; by the chain rule, the gradient of the quadratic residual term is
\begin{equation}
\nabla_\theta\!\left(\frac{1}{2}\|\Delta\mathbf{X}_{\theta,bi}\|^2\right)
=\left(\frac{\partial\hat{\mathbf{X}}_{\theta,bi}}{\partial\theta}\right)^{\!\mathsf{T}}\Delta\mathbf{X}_{\theta,bi},
\end{equation}
which also vanishes identically at $\theta=\theta^{(m)}$ because $\left.\Delta\mathbf{X}_{\theta,bi}\right|_{\theta=\theta^{(m)}}=\mathbf{0}$. Thus, the first-order gradient of $\mathcal{L}_{\mathrm{FP}}^{(m)}(\theta)$ at $\theta=\theta^{(m)}$ is determined entirely by the linear virtual-work inner product term.

In the surrogate objective $\mathcal{L}_{\mathrm{drift}}(\theta)$ of the main text (Eq.~\eqref{eq:drift_loss}), the teacher energies $E_{bi}^{(m)}$, normal forces $\mathbf{F}_{bi}^{\perp(m)}$, and weights $w_{bi}^{(m)}$ are all wrapped in $\operatorname{sg}(\cdot)$ and detached from the computational graph, leaving only $\hat{\mathbf{X}}_{\theta,bi}$ differentiable with respect to $\theta$. Consequently, at $\theta=\theta^{(m)}$, the parameter gradients of $\mathcal{L}_{\mathrm{FP}}^{(m)}(\theta)$ and $\mathcal{L}_{\mathrm{drift}}(\theta)$ are strictly proportional:
\begin{align}
\left.\nabla_\theta\mathcal{L}_{\mathrm{FP}}^{(m)}(\theta)\right|_{\theta=\theta^{(m)}}
&=\eta\left.\nabla_\theta\mathcal{L}_{\mathrm{drift}}(\theta)\right|_{\theta=\theta^{(m)}} \nonumber\\
&=-\frac{\eta}{B}\sum_{b=1}^{B}\frac{1}{n_b}\sum_{i\in\mathcal{I}}\operatorname{sg}\!\left(w_{bi}^{(m)}\right)
\left(\frac{\partial\hat{\mathbf{X}}_{\theta,bi}}{\partial\theta}\right)_{\theta^{(m)}}^{\!\mathsf{T}}
\operatorname{sg}\!\left(\mathbf{F}_{bi}^{\perp(m)}\right).
\label{eq:si_gradient_equivalence}
\end{align}
In standard first-order stochastic optimizers, the positive scalar factor $\eta>0$ can be absorbed directly into the effective learning rate, so minimizing $\mathcal{L}_{\mathrm{drift}}(\theta)$ follows the exact first-order parameter update trajectory of the physical fixed-point regression at every step. Moreover, detaching $\mathbf{F}_{bi}^{\perp(m)}$ via $\operatorname{sg}(\cdot)$ avoids backpropagating through the frozen teacher force field, eliminating second-order PES Hessian ($\nabla^2 U_{\mathrm{T}}$) evaluations while focusing parameter updates on the high-energy saddle region through $w_{bi}^{(m)}$.

\subsection*{S2. Network Architecture and Training Configuration}
\label{sec:si_architecture}

\begin{figure*}[htbp]
\centering
\includegraphics[width=0.98\textwidth]{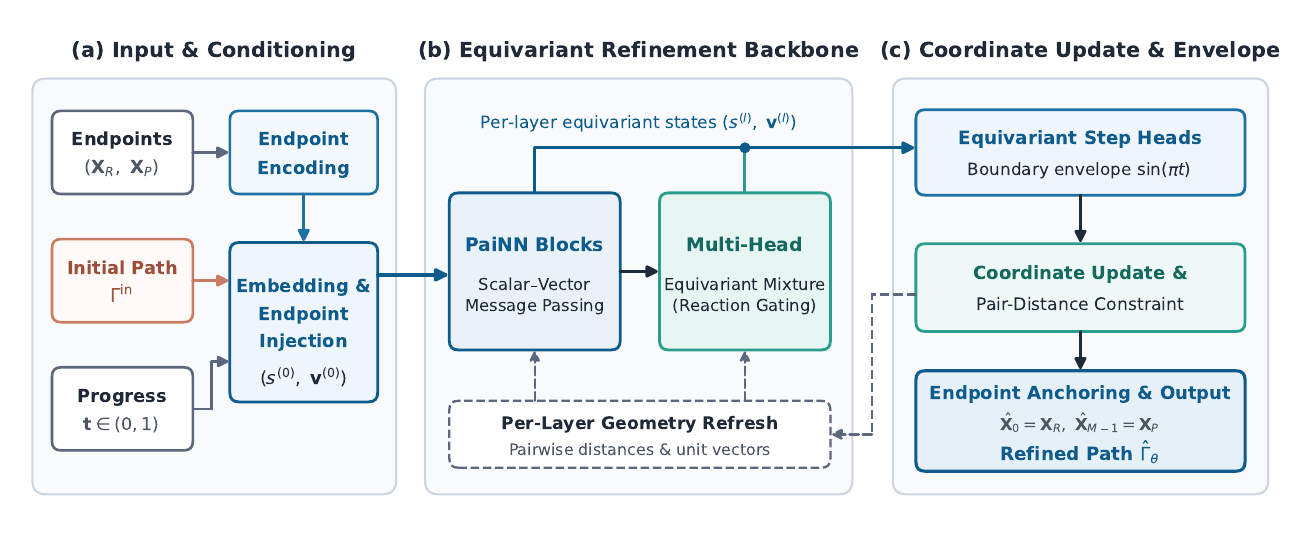}
\caption{Overview of the PathRefiner architecture. (a) Input representation and endpoint conditioning module; (b) equivariant refinement backbone consisting of scalar--vector message-passing blocks and reaction-level multi-head equivariant mixture layers; (c) per-layer coordinate updates modulated by the $\sin(\pi t)$ boundary envelope with pair-distance floor projection and strict endpoint anchoring.}
\label{fig:si_architecture}
\end{figure*}

As illustrated in Figure~\ref{fig:si_architecture}, PathRefiner employs a 6-layer SE(3)-equivariant PaiNN-style~\cite{kristoftschutt2021equivariant} scalar--vector architecture with mixed channel width ($C_0=192$ in layers $0\text{--}2$, linearly transitioning to $C_{\mathrm{back}}=128$ in layers $3\text{--}5$). The Kabsch-aligned reactant and product endpoints $(\mathbf{X}_R,\mathbf{X}_P)$ are first passed once through the encoder stack to obtain static scalar and vector representations $(s_R,\mathbf{v}_R)$ and $(s_P,\mathbf{v}_P)$, which are linearly projected and added---together with atomic embeddings and sinusoidal progress encodings of $t_i\in(0,1)$---into the initial internal image features $(s_i^{(0)},\mathbf{v}_i^{(0)})$. Equivariant message passing operates independently on the 3D molecular graph of each internal image within cutoff $r_{\mathrm{cut}}=5.0\,\text{\AA}$ using 50 Bessel radial basis functions and cosine cutoff envelopes, refreshing interatomic distances and unit direction vectors from the updated coordinates before each layer.

In the back layers ($l\in\{3,4,5\}$), each layer consists of $H=4$ parallel PaiNN heads $\{\mathcal{P}_{l,h}\}_{h=1}^H$. Mean- and max-pooled scalar features over all internal images and real atoms of reaction $b$ form a reaction-level descriptor $\mathbf{e}_b$, which passes through a gating MLP, parameter-free layer normalization, and softmax ($\tau_{\mathrm{head}}=1.0$) to yield shared mixture weights $\boldsymbol{\alpha}_b\in\Delta^{H-1}$:
\begin{equation}
(\hat{s}_{b,i}^{(l)},\hat{\mathbf{v}}_{b,i}^{(l)})=\sum_{h=1}^{H}\alpha_{b,h}\,\mathcal{P}_{l,h}\big(s_{b,i}^{(l)},\mathbf{v}_{b,i}^{(l)}\big).
\label{eq:si_multihead_mixture}
\end{equation}

At each layer $l$, a zero-initialized equivariant step head $\mathcal{H}_l$ predicts coordinate displacements modulated by the smooth boundary envelope $\sin(\pi t_i)$, combined with a short-range empirical Morse pair force $\mathbf{F}_{\mathrm{Morse},i}^{\perp(l)}$ projected orthogonal to the reaction chord:
\begin{equation}
\tilde{\mathbf{X}}_i^{(l+1)}=\mathbf{X}_i^{(l)}+0.1\,\mathbf{F}_{\mathrm{Morse},i}^{\perp(l)}+\sin(\pi t_i)\,\mathcal{H}_l\!\left(s_i^{(l+1)},\mathbf{v}_i^{(l+1)}\right).
\label{eq:si_coord_step}
\end{equation}
To prevent severe atomic core overlaps during intermediate updates, any pair with distance $\tilde{d}_{uv}$ below a learned element-pair floor $r_{uv}^{\mathrm{floor}}$ (bounded above by physical covalent-bond priors) is separated by a single center-of-mass-preserving projection:
\begin{equation}
\mathbf{x}_{i,u}^{(l+1)}=\tilde{\mathbf{x}}_{i,u}^{(l+1)}+\frac{1}{2}\sum_{v\neq u}\max\!\big(0,\,r_{uv}^{\mathrm{floor}}-\tilde{d}_{uv}\big)\frac{\tilde{\mathbf{x}}_{i,u}^{(l+1)}-\tilde{\mathbf{x}}_{i,v}^{(l+1)}}{\tilde{d}_{uv}+\varepsilon},
\label{eq:si_pair_floor}
\end{equation}
which acts as the identity map for all non-colliding configurations and does not interfere with physical drift relaxation near the transition state. Outside the 6-layer loop, both endpoints remain strictly anchored ($\hat{\mathbf{X}}_0=\mathbf{X}_R$, $\hat{\mathbf{X}}_{M-1}=\mathbf{X}_P$).

Table~\ref{tab:si_hyperparams} summarizes the core architecture and training hyperparameters. Table~\ref{tab:si_ablation_weights} compares three trained models on the Transition1x test set ($N=1,007$, $M=15$): an earlier uniform-width SWA model trained and evaluated on Linear initial paths (\textbf{Linear prior}, $C=256$, 17.63M parameters), the single best validation checkpoint of the mixed-width IDPP-trained model (\textbf{IDPP-noSWA}, epoch 151, 5.89M parameters), and the final SWA checkpoint averaged uniformly over 7 checkpoints spanning epochs 139--164 (\textbf{IDPP-SWA}).

\begin{table}[htbp]
\centering
\small
\caption{PathRefiner architecture and training hyperparameters.}
\label{tab:si_hyperparams}
\resizebox{\linewidth}{!}{%
\begin{tabular}{ll}
\toprule
Hyperparameter & Value \\
\midrule
Refinement layers $L$ & 6 (3 PaiNN + 3 multi-head mixture) \\
Channel widths $(C_0 \to C_{\mathrm{back}})$ & $192 \to 128$ \\
Mixture heads $H$ / temperature $\tau_{\mathrm{head}}$ & $4$ / $1.0$ \\
Cutoff radius $r_{\mathrm{cut}}$ / Bessel RBFs & $5.0\,\text{\AA}$ / 50 ($r_{\mathrm{offset}}=0.5\,\text{\AA}$) \\
Trainable parameters & 5,889,465 (5.89M) \\
\midrule
Training prior & Online IDPP (100 steps, $f_{\max}=0.1\,\mathrm{eV/\text{\AA}}$) \\
Path frames $M$ / min gap $\Delta t_{\min}$ & 15 / 0.02 (training input noise $\sigma_{\mathrm{in}}=0.2\,\text{\AA}$) \\
Softmax temperature $T$ / velocity weight $\lambda_{\mathrm{vel}}$ & $0.2\,\mathrm{eV}$ / $0.1$ \\
Optimizer / LR schedule / batch size $B$ & AdamW (wd $=0.01$), cosine $10^{-4}\to 10^{-6}$, $B=20$ \\
SWA checkpoint window & 7 checkpoints across epochs 139--164 (best at ep 151) \\
\bottomrule
\end{tabular}%
}
\end{table}

\begin{table}[htbp]
\centering
\small
\caption{Comparison of training priors and SWA checkpoint averaging on the Transition1x test set ($N=1,007$, $M=15$).}
\label{tab:si_ablation_weights}
\begin{tabular}{lccc}
\toprule
Model & $|\Delta E^\ddagger|$ MAE (eV) $\downarrow$ & Median (eV) $\downarrow$ & TS-RMSD (\AA) $\downarrow$ \\
\midrule
Linear prior & 0.3688 & 0.1770 & 0.3057 \\
IDPP-noSWA   & 0.3697 & 0.1905 & 0.2903 \\
IDPP-SWA     & \textbf{0.3356} & \textbf{0.1736} & \textbf{0.2901} \\
\bottomrule
\end{tabular}
\end{table}

\subsection*{S3. Downstream Transition-State Optimization Setup}
\label{sec:si_downstream_ts}

Downstream quantum-chemical transition-state optimizations are conducted on the same random subset of 300 reactions from the Transition1x test set. For each reaction, 20-frame Linear, IDPP, and PathRefiner pathways and 15-frame Drift-React pathways (from the model trained on the identical Transition1x 8:1:1 split under its published configuration) are first scored via a single parallel, gradient-free single-point energy pass using the frozen EquiformerV2 potential, and the highest-energy internal image $i^\star=\arg\max_{i\in\mathcal{I}}U_{\mathrm{T}}(\mathbf{X}_i)$ is extracted as the initial transition-state guess. Each initial guess is then optimized at the $\omega$B97X/6-31G(d) level (charge 0, singlet multiplicity) using ORCA 6.1.1~\cite{neese2022software} with the input specification `\texttt{!\ wB97X 6-31G(d) OptTS}' and geometry block `\texttt{\%geom Calc\_Hess true;} \texttt{MaxIter 100;} \texttt{TolMAXG 0.001 end}', which computes an exact analytical DFT Hessian once at step 0 and updates the Hessian via Bofill quasi-Newton steps during subsequent P-RFO iterations (up to 100 steps).

Prior to geometry optimization, the initial-guess barrier MAE ($\text{Init.\ MAE}$) evaluated by EquiformerV2 across the 300 sampled pathways is 4.2106~eV (Linear), 2.5541~eV (IDPP), 1.3429~eV (Drift-React), and 0.3481~eV (PathRefiner). Across the 300 reactions, optimizations initialized from Linear, IDPP, Drift-React, and PathRefiner converge in 66.0\% (198/300), 85.0\% (255/300), 81.0\% (243/300), and 96.0\% (288/300) of cases, respectively. Independent harmonic frequency calculations were performed on all 984 converged geometries, confirming exactly one imaginary frequency in each case. Defining a valid TS outcome as a converged optimization with a single imaginary frequency whose final single-point DFT total energy lies within $|\Delta E_{\mathrm{TS}}|=|E_{\mathrm{opt}}^{\mathrm{DFT}}-E_{\mathrm{TS,ref}}^{\mathrm{DFT}}|\le 1$~kcal/mol of the reference transition state yields valid TS rates of 55.3\% (166/300) for Linear, 76.0\% (228/300) for IDPP, 69.7\% (209/300) for Drift-React, and 85.0\% (255/300) for PathRefiner. To complement the full 300-reaction optimization statistics in Table~\ref{tab:downstream_orca} with converged-subset analyses, Table~\ref{tab:si_orca_paired} reports optimization step counts on each method's own converged subset, on the common 4-method converged intersection ($N=167$), and in pairwise comparisons between each baseline and PathRefiner (PR)---including both optimization steps on their shared converged subset and the counts of reactions where only PathRefiner succeeded versus only the baseline succeeded (`PR-Only / Base-Only'). Across these pairwise converged subsets, PathRefiner reduces median optimization steps by 75.0\% over Linear ($N=194$), 66.7\% over IDPP ($N=250$), and 41.2\% over Drift-React ($N=239$).

\begin{table}[htbp]
\centering
\small
\caption{Optimization step statistics on per-method and common converged subsets, and single-method success counts relative to PathRefiner (PR).}
\label{tab:si_orca_paired}
\begin{tabular}{lccccc}
\toprule
\multicolumn{6}{l}{\textit{(a) Per-method converged subsets and common 4-method converged intersection ($N=167$)}} \\
 & \multicolumn{3}{c}{Per-Method Converged} & \multicolumn{2}{c}{All-4 Converged ($N=167$)} \\
\cmidrule(lr){2-4}\cmidrule(lr){5-6}
Method & $N_{\mathrm{conv}}$ & Mean & Median & Mean & Median \\
\midrule
Linear      & 198 & 41.10 & 36.0 & 38.68 & 32.0 \\
IDPP        & 255 & 36.70 & 30.0 & 30.33 & 26.0 \\
Drift-React & 243 & 25.46 & 17.0 & 17.99 & 13.0 \\
PathRefiner & \textbf{288} & \textbf{17.46} & \textbf{12.5} & \textbf{12.18} & \textbf{8.0} \\
\bottomrule
\end{tabular}

\vspace{6pt}

\begin{tabular}{lcccccc}
\toprule
\multicolumn{7}{l}{\textit{(b) Pairwise common converged subsets and single-method successes across all 300 reactions}} \\
 & \multicolumn{2}{c}{Baseline Steps} & \multicolumn{2}{c}{PathRefiner Steps} & \multicolumn{2}{c}{PR-Only / Base-Only (300)} \\
\cmidrule(lr){2-3}\cmidrule(lr){4-5}\cmidrule(lr){6-7}
Baseline ($N_{\mathrm{both}}$) & Mean & Median & Mean & Median & Conv. & Valid TS \\
\midrule
Linear ($N=194$)      & 40.84 & 36.0 & \textbf{14.49} & \textbf{9.0}  & 94 / 4 & 97 / 8 \\
IDPP ($N=250$)        & 36.34 & 30.0 & \textbf{15.02} & \textbf{10.0} & 38 / 5 & 38 / 11 \\
Drift-React ($N=239$) & 25.15 & 17.0 & \textbf{14.92} & \textbf{10.0} & 49 / 4 & 56 / 10 \\
\bottomrule
\end{tabular}
\end{table}

\subsection*{S4. EqV2-NEB Path Optimization and Stratified Statistics}
\label{sec:si_eqv2_neb}

To benchmark against online iterative path relaxation on the same potential energy surface, we performed 15-frame NEB optimizations initialized from IDPP paths using ASE~\cite{larsen2017atomic} on the EquiformerV2 potential across the Transition1x test set, employing the FIRE optimizer (time step $\Delta t=0.15$, maximum step size \texttt{maxstep=0.2}~\AA{}, spring constant $k=0.1$, maximum total steps 200, and force convergence threshold $f_{\max}=0.05\,\mathrm{eV}/\text{\AA}$). Out of 1,007 test reactions, 54 aborted due to numerical degeneracy in the potential evaluation caused by colliding or collinear intermediate geometries, leaving 953 completed reactions. Table~\ref{tab:si_eqv2_neb} reports the error breakdown stratified by convergence status.

\begin{table}[htbp]
\centering
\small
\caption{Stratified EqV2-NEB error breakdown by convergence status.}
\label{tab:si_eqv2_neb}
\begin{tabular}{lccccc}
\toprule
 & & \multicolumn{2}{c}{Barrier Error $|\Delta E^\ddagger|$ (eV) $\downarrow$} & \multicolumn{2}{c}{TS-RMSD (\AA) $\downarrow$} \\
\cmidrule(lr){3-4}\cmidrule(lr){5-6}
Subset & Reactions & MAE & Median & Mean & Median \\
\midrule
All         &  953 & 0.8725 & 0.0324 & 0.4483 & 0.1106 \\
Converged   &  532 & 0.0402 & 0.0206 & 0.1201 & 0.0491 \\
Unconverged &  421 & 1.9242 & 0.1546 & 0.8629 & 0.3621 \\
\bottomrule
\end{tabular}
\end{table}

\subsection*{S5. Whole-Path Normal-Force Residuals, Fixed-Point Self-Iteration, Equivalent Hydrogen Examples, and Full DORTS-1K Extrapolation}
\label{sec:si_whole_path_ood}

\begin{figure*}[htbp]
\centering
\includegraphics[width=0.98\textwidth]{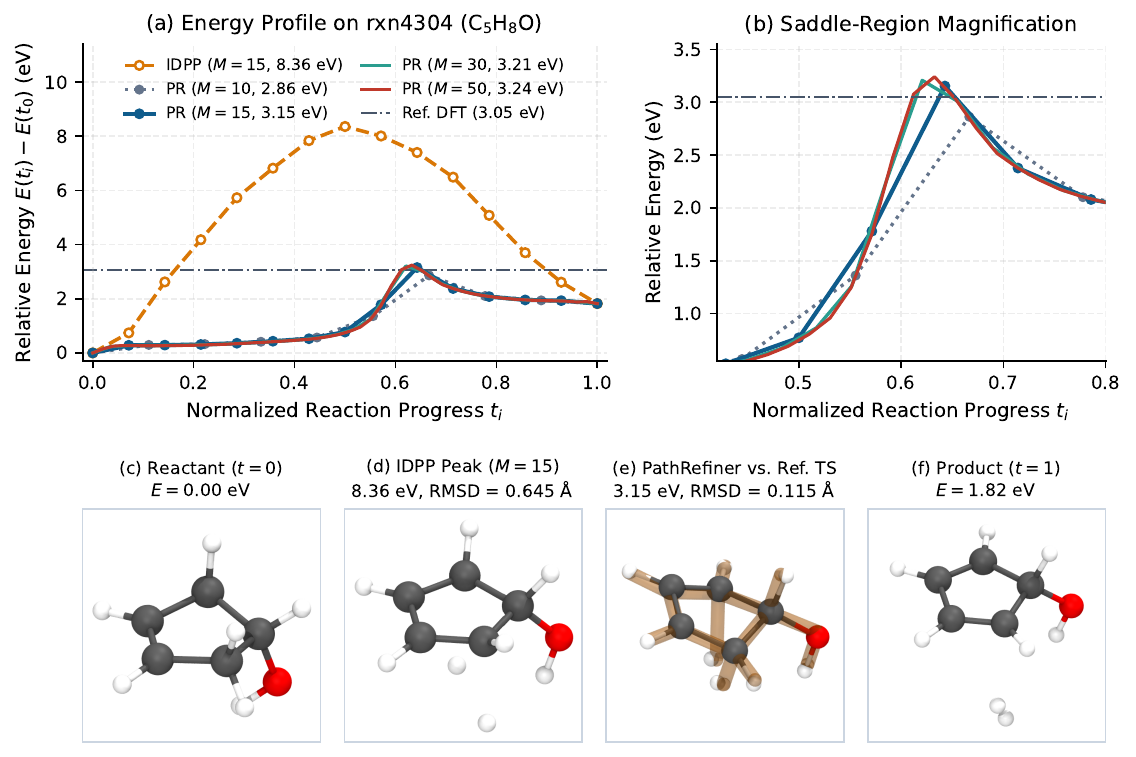}
\caption{Multi-resolution energy profiles and VMD~\cite{humphrey1996vmd} molecular structures for representative reaction \texttt{rxn4304} ($\mathrm{C_5H_8O}$, $\mathrm{H_2}$ elimination). (a) EquiformerV2 relative energy profile $E(t_i)-E(t_0)$ for IDPP ($M=15$) and PathRefiner across $M\in\{10,15,30,50\}$ frames; (b) saddle-region magnification; (c--f) geometries of the reactant, the initial guess at the IDPP energy-peak frame (8.36~eV, RMSD = 0.645~\AA{}), the PathRefiner $M=15$ transition-state guess (solid CPK) overlaid on the reference DFT transition state (translucent amber, RMSD = 0.115~\AA{}), and the product.}
\label{fig:si_profile_vmd}
\end{figure*}

Table~\ref{tab:si_fperp} summarizes the whole-path normal-force root-mean-square residual $\|\mathbf{F}^\perp\|_{\mathrm{RMS}}$ before and after single-step PathRefiner refinement across initial priors on the Transition1x test set, together with the extended 50-frame resolution test. Figure~\ref{fig:si_profile_vmd} further illustrates the continuous multi-resolution energy profiles ($M\in\{10,15,30,50\}$) and corresponding 3D molecular structures rendered with VMD~\cite{humphrey1996vmd} on a representative reaction (\texttt{rxn4304}, $\mathrm{C_5H_8O}$ $\mathrm{H_2}$ elimination): all four resolutions follow a smooth, mutually consistent pathway that eliminates the spurious 8.36~eV barrier of IDPP and aligns closely with the reference DFT saddle geometry (Kabsch TS-RMSD reduced from 0.645~\AA{} for IDPP to 0.115~\AA{} at $M=15$), while denser grids ($M=30,50$) smoothly resolve the narrow barrier crest. To verify whether the learned operator behaves as a stable fixed-point contraction at inference, Table~\ref{tab:si_self_iter} evaluates repeated self-iteration $\hat{\Gamma}^{(k)}=\mathcal{G}_\theta(\mathbf{X}_R,\mathbf{X}_P,\hat{\Gamma}^{(k-1)},\mathbf{t})$ for $k=1,2,3,5$ starting from IDPP pathways. While the first pass induces a mean internal-image relaxation displacement of $0.2435\,\text{\AA}$, the second pass drops sharply to $0.0043\,\text{\AA}$ and vanishes below $10^{-4}\,\text{\AA}$ by pass 5, with barrier MAE ($0.3356\to 0.3340\,\mathrm{eV}$), TS-RMSD, and $\|\mathbf{F}^\perp\|_{\mathrm{RMS}}$ remaining completely stable without degradation, directly confirming near-idempotent fixed-point contraction.

To illustrate the equivalent-atom permutation effect discussed in the main text, evaluating graph-automorphism-invariant Kabsch alignment over the reference TS bonding graph lowers the mean TS-RMSD of PathRefiner (IDPP) from $0.2901\,\text{\AA}$ to $0.2804\,\text{\AA}$ across the 1,007 test reactions. On representative reactions featuring $120^\circ$ methyl hydrogen rotations, the apparent inflation under fixed-index alignment is substantial despite negligible barrier errors: for \texttt{rxn3951} ($\mathrm{C_4H_6N_2}$, $|\Delta E^\ddagger|=0.0147\,\mathrm{eV}$), symmetry-aware alignment drops the TS-RMSD from $0.8218\,\text{\AA}$ to $0.0617\,\text{\AA}$; for \texttt{rxn5742} ($\mathrm{C_6H_{12}O}$, $|\Delta E^\ddagger|=0.0235\,\mathrm{eV}$), from $0.6249\,\text{\AA}$ to $0.1744\,\text{\AA}$; and for \texttt{rxn0841} ($\mathrm{C_4H_6O_2}$, $|\Delta E^\ddagger|=0.0721\,\mathrm{eV}$), from $0.7388\,\text{\AA}$ to $0.2154\,\text{\AA}$---all three involving solely permutations of three equivalent methyl hydrogens with zero heavy-atom relabeling.

Table~\ref{tab:si_dorts_full} reports the zero-shot size-extrapolation breakdown across all 369 pure-CHNO reactions with paired endpoints in DORTS-1K, illustrating the gradual error growth beyond the $\le 7$ heavy-atom training ceiling.

\begin{table}[t]
\centering
\small
\caption{Whole-path normal-force residual $\|\mathbf{F}^\perp\|_{\mathrm{RMS}}$ across initial priors ($M=15$) and extended 50-frame evaluation on the Transition1x test set ($N=1,007$).}
\label{tab:si_fperp}
\resizebox{\linewidth}{!}{%
\begin{tabular}{lcccc}
\toprule
Method / Setting & $|\Delta E^\ddagger|$ MAE (eV) $\downarrow$ & Median (eV) $\downarrow$ & TS-RMSD (\AA) $\downarrow$ & $\|\mathbf{F}^\perp\|_{\mathrm{RMS}}$ (eV/\AA) $\downarrow$ \\
\midrule
Linear ($M=15$)                 & 4.0862 & 3.3762 & 0.4227 & 3.3379 \\
IDPP ($M=15$)                   & 2.6342 & 2.3635 & 0.4248 & 2.4396 \\
Geodesic ($M=15$)               & 1.4253 & 1.2440 & 0.3518 & 1.8363 \\
\midrule
PathRefiner (Linear, $M=15$)    & 0.3454 & 0.1715 & 0.2924 & 1.1989 \\
PathRefiner (IDPP, $M=15$)      & 0.3356 & 0.1736 & 0.2901 & 1.1987 \\
PathRefiner (Geodesic, $M=15$)  & \textbf{0.3130} & \textbf{0.1675} & \textbf{0.2874} & \textbf{1.1949} \\
PathRefiner (IDPP, $M=50$)      & 0.4034 & 0.2363 & 0.2887 & 1.2020 \\
\bottomrule
\end{tabular}%
}
\end{table}

\begin{table}[t]
\centering
\small
\caption{Inference-time multi-step self-iteration stability of PathRefiner on the Transition1x test set ($N=1,007$, $M=15$, IDPP prior).}
\label{tab:si_self_iter}
\begin{tabular}{cccccc}
\toprule
Passes $k$ & $|\Delta E^\ddagger|$ MAE (eV) & Median (eV) & TS-RMSD (\AA) & $\|\mathbf{F}^\perp\|_{\mathrm{RMS}}$ (eV/\AA) & Step Disp. (\AA) \\
\midrule
1 & 0.3356 & 0.1736 & 0.2901 & 1.1987 & 0.2435 \\
2 & 0.3344 & 0.1712 & 0.2897 & 1.1971 & 0.0043 \\
3 & 0.3342 & 0.1706 & 0.2898 & 1.1973 & 0.0002 \\
5 & 0.3340 & 0.1720 & 0.2898 & 1.1973 & $<0.0001$ \\
\bottomrule
\end{tabular}
\end{table}

\clearpage
\begin{table}[!ht]
\centering
\small
\caption{Zero-shot size-extrapolation breakdown across all 369 pure-CHNO reactions in DORTS-1K.}
\label{tab:si_dorts_full}
\begin{tabular}{llccc}
\toprule
 & & \multicolumn{2}{c}{$|\Delta E^\ddagger|$ (eV) $\downarrow$} & \\
\cmidrule(lr){3-4}
Heavy-Atom Bin & Method & MAE & Median & TS-RMSD (\AA) $\downarrow$ \\
\midrule
\multirow{3}{*}{1--7 heavy ($N=23$)}
 & Linear             & 2.3632 & 1.3945 & \textbf{0.3023} \\
 & IDPP               & 1.4400 & 1.2500 & 0.3198 \\
 & PathRefiner (IDPP) & \textbf{0.2141} & \textbf{0.1543} & 0.3112 \\
\midrule
\multirow{3}{*}{8--10 heavy ($N=118$)}
 & Linear             & 2.6112 & 2.1982 & 0.3521 \\
 & IDPP               & 1.6742 & 1.6250 & 0.3554 \\
 & PathRefiner (IDPP) & \textbf{0.6080} & \textbf{0.4634} & \textbf{0.3440} \\
\midrule
\multirow{3}{*}{11--15 heavy ($N=154$)}
 & Linear             & 3.1518 & 2.4233 & \textbf{0.4091} \\
 & IDPP               & 1.9343 & 1.9668 & 0.4111 \\
 & PathRefiner (IDPP) & \textbf{1.8363} & \textbf{0.9102} & 0.4211 \\
\midrule
\multirow{3}{*}{$>15$ heavy ($N=74$)}
 & Linear             & 83.7143 & 1.9609 & 0.4244 \\
 & IDPP               & \textbf{1.8958} & \textbf{1.9102} & \textbf{0.4235} \\
 & PathRefiner (IDPP) & 5.7265 & 3.9775 & 0.4967 \\
\midrule
\multirow{3}{*}{All pure-CHNO ($N=369$)}
 & Linear             & 19.0859 & 2.1709 & \textbf{0.3873} \\
 & IDPP               & \textbf{1.8126} & 1.7734 & 0.3901 \\
 & PathRefiner (IDPP) & 2.1226 & \textbf{0.8086} & 0.4048 \\
\bottomrule
\end{tabular}
\end{table}


\clearpage
\begin{thebibliography}{54}

\bibitem{jonsson1998neb}
Hannes J\'{o}nsson, Greg Mills, and Karsten~W. Jacobsen.
\newblock Nudged elastic band method for finding minimum energy paths of transitions.
\newblock In {\em Classical and Quantum Dynamics in Condensed Phase Simulations}, pages 385--404. World Scientific, 1998.

\bibitem{henkelman2000climbing}
Graeme Henkelman, Blas~P. Uberuaga, and Hannes J\'{o}nsson.
\newblock A climbing image nudged elastic band method for finding saddle points and minimum energy paths.
\newblock {\em The Journal of Chemical Physics}, 113(22):9901--9904, 2000.

\bibitem{weinan2002string}
Weinan E, Weiqing Ren, and Eric Vanden-Eijnden.
\newblock String method for the study of rare events.
\newblock {\em Physical Review B}, 66(5):052301, 2002.

\bibitem{vandeneijnden2009revisiting}
Eric Vanden-Eijnden and Maddalena Venturoli.
\newblock {Revisiting the finite temperature string method for the calculation of reaction tubes and free energies}.
\newblock {\em The Journal of Chemical Physics}, 130(19):194103, 2009.

\bibitem{behn2011fsm}
Andrew Behn, Paul~M. Zimmerman, Alexis~T. Bell, and Martin Head-Gordon.
\newblock Efficient exploration of reaction paths via a freezing string method.
\newblock {\em The Journal of Chemical Physics}, 135(22):224108, 2011.

\bibitem{zimmerman2013gsm}
Paul Zimmerman.
\newblock Reliable transition state searches integrated with the growing string method.
\newblock {\em Journal of Chemical Theory and Computation}, 9(7):3043--3050, 2013.

\bibitem{li2022time}
Wenjin Li.
\newblock {Time-Lagged Flux in the Transition Path Ensemble: Flux Maximization and Relation to Transition Path Theory}.
\newblock {\em The Journal of Physical Chemistry A}, 126(23):3797--3810, 2022.

\bibitem{han2026stringnet}
Jiayue Han, Zhiyou Wu, Shuting Gu, and Xiang Zhou.
\newblock {StringNET: Neural Network Based Variational Method for Transition Pathways}.
\newblock {\em Communications in Computational Physics}, 41(1):116--152, 2027.

\bibitem{ramakrishnan2025implicit}
Kalyan Ramakrishnan, Lars~L. Schaaf, Chen Lin, Guangrun Wang, and Philip Torr.
\newblock {Implicit neural representations for chemical reaction paths}.
\newblock {\em The Journal of Chemical Physics}, 163(3):034109, 2025.

\bibitem{smith2017ani}
J.~S. Smith, O.~Isayev, and A.~E. Roitberg.
\newblock {ANI-1: an extensible neural network potential with DFT accuracy at force field computational cost}.
\newblock {\em Chemical Science}, 8(4):3192--3203, 2017.

\bibitem{schutt2018schnet}
K.~T. Sch{\"u}tt, H.~E. Sauceda, P.-J. Kindermans, A.~Tkatchenko, and K.-R. M{\"u}ller.
\newblock {SchNet -- A deep learning architecture for molecules and materials}.
\newblock {\em The Journal of Chemical Physics}, 148(24):241722, 2018.

\bibitem{unke2019physnet}
Oliver~T. Unke and Markus Meuwly.
\newblock {PhysNet: A Neural Network for Predicting Energies, Forces, Dipole Moments, and Partial Charges}.
\newblock {\em Journal of Chemical Theory and Computation}, 15(6):3678--3693, 2019.

\bibitem{linfengzhang2018end}
Linfeng Zhang, Jiequn Han, Han Wang, Wissam~A. Saidi, Roberto Car, and Weinan E.
\newblock {End-to-end Symmetry Preserving Inter-atomic Potential Energy Model for Finite and Extended Systems}.
\newblock In {\em Advances in Neural Information Processing Systems 31}, pages 4436--4446, 2018.

\bibitem{batzner2022e}
Simon Batzner, Albert Musaelian, Lixin Sun, Mario Geiger, Jonathan~P. Mailoa, Mordechai Kornbluth, Nicola Molinari, Tess~E. Smidt, and Boris Kozinsky.
\newblock {E(3)-equivariant graph neural networks for data-efficient and accurate interatomic potentials}.
\newblock {\em Nature Communications}, 13(1):2453, 2022.

\bibitem{kristoftschutt2021equivariant}
Kristof~T. Sch{\"u}tt, Oliver~T. Unke, and Michael Gastegger.
\newblock {Equivariant message passing for the prediction of tensorial properties and molecular spectra}.
\newblock In {\em Proceedings of the 38th International Conference on Machine Learning (ICML)}, volume 139 of {\em Proceedings of Machine Learning Research}, pages 9377--9388, 2021.

\bibitem{musaelian2023learning}
Albert Musaelian, Simon Batzner, Anders Johansson, Lixin Sun, Cameron~J. Owen, Mordechai Kornbluth, and Boris Kozinsky.
\newblock {Learning local equivariant representations for large-scale atomistic dynamics}.
\newblock {\em Nature Communications}, 14(1):579, 2023.

\bibitem{philipptholke2022torchmd}
Philipp Th{\"o}lke and Gianni De~Fabritiis.
\newblock {TorchMD-NET: Equivariant Transformers for Neural Network based Molecular Potentials}.
\newblock In {\em International Conference on Learning Representations (ICLR)}, 2022.

\bibitem{unke2021spookynet}
Oliver~T. Unke, Stefan Chmiela, Michael Gastegger, Kristof~T. Sch{\"u}tt, Huziel~E. Sauceda, and Klaus-Robert M{\"u}ller.
\newblock {SpookyNet: Learning force fields with electronic degrees of freedom and nonlocal effects}.
\newblock {\em Nature Communications}, 12(1):7273, 2021.

\bibitem{johannesgasteiger2020directional}
Johannes Gasteiger, Janek Gro{\ss}, and Stephan G{\"u}nnemann.
\newblock {Directional Message Passing for Molecular Graphs}.
\newblock In {\em International Conference on Learning Representations (ICLR)}, 2020.

\bibitem{johannesgasteiger2021gemnet}
Johannes Gasteiger, Florian Becker, and Stephan G{\"u}nnemann.
\newblock {GemNet: Universal Directional Graph Neural Networks for Molecules}.
\newblock In {\em Advances in Neural Information Processing Systems 34}, pages 6790--6802, 2021.

\bibitem{batatia2022mace}
Ilyes Batatia, D{\'a}vid~P. Kov{\'a}cs, Gregor Simm, Christoph Ortner, and G{\'a}bor Cs{\'a}nyi.
\newblock {MACE: Higher Order Equivariant Message Passing Neural Networks for Fast and Accurate Force Fields}.
\newblock In {\em Advances in Neural Information Processing Systems 35}, pages 11423--11436, 2022.

\bibitem{mlip2026tsworkflow}
Qiyuan Zhao, Yunhong Han, Duo Zhang, et~al.
\newblock {Harnessing Machine Learning to Enhance Transition State Search with Interatomic Potentials and Generative Models}.
\newblock {\em Advanced Science}, 12(34):e06240, 2025.

\bibitem{li2024transition}
Bowen Li, Jin Xiao, Ya~Gao, John Z.~H. Zhang, and Tong Zhu.
\newblock {Transition State Searching Accelerated by Neural Network Potential}.
\newblock {\em Journal of Chemical Information and Modeling}, 65(5):2297--2303, 2025.

\bibitem{schreiner2022transition}
Mathias Schreiner, Arghya Bhowmik, Tejs Vegge, Jonas Busk, and Ole Winther.
\newblock {Transition1x -- a dataset for building generalizable reactive machine learning potentials}.
\newblock {\em Scientific Data}, 9(1):779, 2022.

\bibitem{lee2025halo}
Minhyeok Lee, Jinyoung Jeong, Islambek Ashyrmamatov, Umit~V. Ucak, Sunwoo Kim, Juyong Lee, and Eunji Sim.
\newblock A dataset of chemical reaction pathways incorporating halogen chemistry.
\newblock {\em Scientific Data}, 12(1):1655, 2025.

\bibitem{cui2025large}
Taoyong Cui, Yunhong Han, Haojun Jia, Chenru Duan, and Qiyuan Zhao.
\newblock {A Large Scale Molecular Hessian Database for Optimizing Reactive Machine Learning Interatomic Potentials}.
\newblock {\em Scientific Data}, 13(1):37, 2026.

\bibitem{ilyesbatatia2023foundation}
Ilyes Batatia, Philipp Benner, Yuan Chiang, et~al.
\newblock {A foundation model for atomistic materials chemistry}.
\newblock {\em The Journal of Chemical Physics}, 163(18):184110, 2025.

\bibitem{davidpeterkovacs2023mace}
D{\'a}vid~P{\'e}ter Kov{\'a}cs, J.~Harry Moore, Nicholas~J. Browning, et~al.
\newblock {MACE-OFF: Short-Range Transferable Machine Learning Force Fields for Organic Molecules}.
\newblock {\em Journal of the American Chemical Society}, 147(21):17598--17611, 2025.

\bibitem{zhang2026graph}
Duo Zhang, Anyang Peng, Chun Cai, et~al.
\newblock {A graph neural network for the era of large atomistic models}.
\newblock {\em npj Computational Materials}, 12(1):276, 2026.

\bibitem{yin2025alphanet}
Bangchen Yin, Jiaao Wang, Weitao Du, et~al.
\newblock {AlphaNet: scaling up local-frame-based neural network interatomic potentials}.
\newblock {\em npj Computational Materials}, 11(1):332, 2025.

\bibitem{eliaslmann2025egret}
Elias~L. Mann, Corin~C. Wagen, Jonathon~E. Vandezande, Arien~M. Wagen, and Spencer~C. Schneider.
\newblock {Egret-1: Pretrained Neural Network Potentials for Efficient and Accurate Bioorganic Simulation}, 2025.
\newblock arXiv:2504.20955.

\bibitem{petersen2025pinnmep}
Magnus Petersen, Gemma Roig, and Roberto Covino.
\newblock {Follow the MEP: Scalable Neural Representations for Minimum-Energy Path Discovery in Molecular Systems}, 2025.
\newblock arXiv:2504.16381.

\bibitem{nam2025mepin}
Juno Nam, Miguel Steiner, Max Misterka, Soojung Yang, Avni Singhal, and Rafael G{\'o}mez-Bombarelli.
\newblock {Transferable Learning of Reaction Pathways from Geometric Priors}.
\newblock {\em The Journal of Physical Chemistry Letters}, 16(45):11690--11699, 2025.

\bibitem{kiyoungseong2024transition}
Kiyoung Seong, Seonghyun Park, Seonghwan Kim, Woo~Youn Kim, and Sungsoo Ahn.
\newblock {Transition Path Sampling with Improved Off-Policy Training of Diffusion Path Samplers}.
\newblock In {\em International Conference on Learning Representations (ICLR)}, 2025.

\bibitem{hyukjunlim2026priori}
Hyukjun Lim, Soojung Yang, Lucas Pin{\`e}de, Miguel Steiner, Yuanqi Du, and Rafael G{\'o}mez-Bombarelli.
\newblock {A Priori Sampling of Transition States with Guided Diffusion}, 2026.
\newblock arXiv:2603.25980.

\bibitem{duan2023accurate}
Chenru Duan, Yuanqi Du, Haojun Jia, and Heather~J. Kulik.
\newblock {Accurate transition state generation with an object-aware equivariant elementary reaction diffusion model}.
\newblock {\em Nature Computational Science}, 3(12):1045--1055, 2023.

\bibitem{darouich2026adaptive}
Samir Darouich, Vinh Tong, Tanja Bien, Johannes K{\"a}stner, and Mathias Niepert.
\newblock {Adaptive Transition-State Refinement with Learned Equilibrium Flows}.
\newblock {\em Journal of Chemical Information and Modeling}, 66(4):2154--2165, 2026.

\bibitem{tuo2026flow}
Ping Tuo, Jiale Chen, and Ju~Li.
\newblock {Flow matching for reaction pathway generation}.
\newblock {\em Nature Communications}, 17(1):8769, 2026.

\bibitem{duan2025optimal}
Chenru Duan, Guan-Horng Liu, Yuanqi Du, Tianrong Chen, Qiyuan Zhao, Haojun Jia, Carla~P. Gomes, Evangelos~A. Theodorou, and Heather~J. Kulik.
\newblock {Optimal transport for generating transition states in chemical reactions}.
\newblock {\em Nature Machine Intelligence}, 7(4):615--626, 2025.

\bibitem{holdijk2023stochastic}
Lars Holdijk, Yuanqi Du, Ferry Hooft, Priyank Jaini, Berend Ensing, and Max Welling.
\newblock {Stochastic Optimal Control for Collective Variable Free Sampling of Molecular Transition Paths}.
\newblock In {\em Advances in Neural Information Processing Systems 36}, pages 79540--79556, 2023.

\bibitem{sophiatang2025entangled}
Sophia Tang, Yinuo Zhang, and Pranam Chatterjee.
\newblock {Entangled Schr{\"o}dinger Bridge Matching}.
\newblock In {\em Advances in Neural Information Processing Systems}, volume~39, 2026.
\newblock arXiv:2511.07406.

\bibitem{sanjeevraja2025action}
Sanjeev Raja, Martin {\v{S}}{\'i}pka, Michael Psenka, Tobias Kreiman, Michal Pavelka, and Aditi~S. Krishnapriyan.
\newblock {Action-Minimization Meets Generative Modeling: Efficient Transition Path Sampling with the Onsager-Machlup Functional}.
\newblock In {\em Proceedings of the 42nd International Conference on Machine Learning}, volume 267 of {\em Proceedings of Machine Learning Research}, pages 50972--51008. PMLR, 2025.

\bibitem{hayashi2025generative}
Akihide Hayashi, So~Takamoto, Ju~Li, Yuta Tsuboi, and Daisuke Okanohara.
\newblock {Generative Model for Constructing Reaction Path from Initial to Final States}.
\newblock {\em Journal of Chemical Theory and Computation}, 21(3):1292--1305, 2025.

\bibitem{megias2025iterative}
Alberto Meg{\'i}as, Sergio Contreras~Arredondo, Cheng~Giuseppe Chen, Chenyu Tang, Beno{\^i}t Roux, and Christophe Chipot.
\newblock {Iterative variational learning of committor-consistent transition pathways using artificial neural networks}.
\newblock {\em Nature Computational Science}, 5(7):592--602, 2025.

\bibitem{deng2026generative}
Mingyang Deng, He~Li, Tianhong Li, Yilun Du, and Kaiming He.
\newblock {Generative Modeling via Drifting}.
\newblock In {\em Advances in Neural Information Processing Systems}, volume~39, 2026.
\newblock arXiv:2602.04770.

\bibitem{remischlama2026drift}
R{\'e}mi Schlama and Philippe Schwaller.
\newblock {Drift-React: One-step Generation of Reaction Pathways via SE(3) Drifting Fields}.
\newblock In {\em Advances in Neural Information Processing Systems}, volume~39, 2026.
\newblock arXiv:2605.22990.

\bibitem{smidstrup2014improved}
S{\o}ren Smidstrup, Andreas Pedersen, Kurt Stokbro, and Hannes J{\'o}nsson.
\newblock {Improved initial guess for minimum energy path calculations}.
\newblock {\em The Journal of Chemical Physics}, 140(21):214106, 2014.

\bibitem{zhu2019geodesic}
Xiaolei Zhu, Keiran~C. Thompson, and Todd~J. Mart{\'\i}nez.
\newblock {Geodesic interpolation for reaction pathways}.
\newblock {\em The Journal of Chemical Physics}, 150(16):164103, 2019.

\bibitem{yilunliao2023equiformerv}
Yi-Lun Liao, Brandon Wood, Abhishek Das, and Tess Smidt.
\newblock {EquiformerV2: Improved Equivariant Transformer for Scaling to Higher-Degree Representations}.
\newblock In {\em International Conference on Learning Representations (ICLR)}, 2024.

\bibitem{izmailov2018averaging}
Pavel Izmailov, Dmitrii Podoprikhin, Timur Garipov, Dmitry Vetrov, and Andrew~Gordon Wilson.
\newblock {Averaging Weights Leads to Wider Optima and Better Generalization}.
\newblock In {\em Proceedings of the Thirty-Fourth Conference on Uncertainty in Artificial Intelligence (UAI)}, 2018.

\bibitem{neese2022software}
Frank Neese.
\newblock {Software update: The ORCA program system---Version 6.0}.
\newblock {\em WIREs Computational Molecular Science}, 15(2):e70019, 2025.

\bibitem{ren2026reactive}
Kaipai Ren, Kun Tang, Yujing Zhao, Lei Zhang, Jian Du, Qingwei Meng, and Qilei Liu.
\newblock {Reactive machine learning potential for accelerating transition state search in organic synthesis}.
\newblock {\em Nature Communications}, 17(1):6253, 2026.

\bibitem{larsen2017atomic}
Ask Hjorth~Larsen, Jens J{\o}rgen~Mortensen, Jakob Blomqvist, et~al.
\newblock {The atomic simulation environment---a Python library for working with atoms}.
\newblock {\em Journal of Physics: Condensed Matter}, 29(27):273002, 2017.

\bibitem{humphrey1996vmd}
William Humphrey, Andrew Dalke, and Klaus Schulten.
\newblock {VMD: Visual molecular dynamics}.
\newblock {\em Journal of Molecular Graphics}, 14(1):33--38, 1996.

\end{thebibliography}
\end{document}